\documentclass[aps,prl,reprint,superscriptaddress]{revtex4-2}

\usepackage{amsmath}
\usepackage{amssymb}
\usepackage{amsfonts}
\usepackage{amsthm}
\usepackage{mathtools}
\usepackage{bbm}

\usepackage{graphicx}
\usepackage{dcolumn}
\usepackage{color}
\usepackage{enumerate}
\usepackage{tikz}
\usepackage{comment}
\usepackage{multirow}
\usepackage[colorinlistoftodos]{todonotes}

\usetikzlibrary{arrows.meta}
\definecolor{dfsteel}{HTML}{2E6DA4}\definecolor{dfsky}{HTML}{9DC0DC}
\definecolor{dflilac}{HTML}{D8CCEE}\definecolor{dforange}{HTML}{E5772E}
\usepackage{physics}

\usepackage{hyperref}
\definecolor{blue}{rgb}{0.06, 0.2, 0.65}
\hypersetup{
    breaklinks=true,    
    colorlinks=true,    
    linkcolor=blue,   
    citecolor=blue,  
    urlcolor=blue
}

\def\var#1{\mathrm{Var}\left(#1\right)}

\renewcommand\vec{\boldsymbol}

\def\k{{\vec{k}}}

\def\O{{\mathcal{O}}}

\begin{document}
\raggedbottom
\title{Provably efficient learning of dominant fluctuations in quantum many-body states}

\author{Nisarga Paul}
\email{npaul@caltech.edu}
\affiliation{Department of Physics and Institute for Quantum Information and Matter,
California Institute of Technology, Pasadena, California 91125, USA}

\begin{abstract}
Identifying the most salient features of a quantum many-body state is a central goal across the quantum sciences. We formulate a precise version of this through the lens of unsupervised learning: learning the \textit{dominant fluctuation}, the operator within a prescribed local operator subspace with maximal variance in the given state. This consolidates familiar phenomena including spontaneous symmetry breaking (SSB), long-range order, quantum criticality, and glassiness. These can produce dominant fluctuations with variance of order $n^\gamma$ for system size $n$, with $0<\gamma\leq 1$ a physically informative parameter. We characterize the sample complexity of learning the dominant fluctuation and its variance, proving $\O(n^{1-\gamma})$ complexity is optimal up to log factors for both. For quantum critical states, this implies the ease of learning depends on the most relevant scaling dimension, while for SSB, this implies local order can be detected with $\O(1)$ complexity. We present optimal shadow-tomography-inspired protocols, demonstrate them numerically in quantum spin models, and compare them with a recurrent neural network trained on identical data. We further show that extending this framework to third-order correlations introduces computational hardness. Overall, we combine methods from principal component analysis and quantum tomography to furnish provably efficient, general-purpose unsupervised learning protocols for quantum many-body states.
\end{abstract}

\maketitle

\paragraph*{\textbf{Introduction.}} Discovering the most salient features of complex, novel quantum many-body states is one of the most basic tasks in quantum science. While this task is often left to human intuition and experiment, the success of artificial intelligence raises prospects of autonomous, agnostic modes of discovery. In quantum information and many-body physics, there has been recent progress on state tomography and property learning~\cite{o2016efficient,aaronson2018shadow,huang2020predicting,elben2023randomized} and, separately, unsupervised numerical discovery of new phases of matter~\cite{wang2016discovering,carrasquilla2017machine,van2017learning,hu2017discovering,miles2023machine,gaggioli2025electronic}. This motivates a fundamental question at the heart of our theoretical and experimental capabilities: given a quantum many-body system, how can we most efficiently discover its most salient collective features, such as an order parameter, without \textit{a priori} knowledge of what to measure?

\par 

In this work, we formalize this question for a natural choice of collective feature, the \textit{dominant fluctuation}. Concretely, consider a quantum many-body state $\rho$ on $n$ degrees of freedom and let $\mathcal{P}=\{O_1,\ldots, O_m\}$ be a set of bounded local Hermitian operators. We define the dominant fluctuation of $\rho$ in $\mathcal{P}$ to be the operator $O_{\vec u} = \sum_{a=1}^m  u_a O_a$ with maximal variance $\var{O_{{\vec u}}} \coloneqq \Tr(\rho O_{{\vec u}}^2)-\Tr(\rho O_{\vec u})^2$ over all real unit vectors $\vec u$, denoting the optimum $O_\star$. We call the corresponding variance the \textit{dominant variance} and denote it $\lambda_{\star}$. We will be especially interested in the scaling of $\lambda_{\star}$ with $n$, which is at most $\O(n)$ when $m=\O(n)$ and the operator norms are uniformly bounded.\par

The dominant fluctuation ties together several important, familiar phenomena in quantum many-body physics. For example, spontaneous symmetry breaking (SSB) and long-range order (LRO) manifest as $\lambda_{\star}\sim n$ diverging with system size~\cite{yang1962yang,henley2014density}, with order parameter $O_{\star}$~\footnote{For SSB, this refers to a symmetry-preserving state with long-range connected correlations.}. Quantum critical states in $d$ dimensions produce a power law scaling
$\lambda_{\star}\sim n^{1-2\Delta/d}$ where $\Delta$ is the
smallest positive scaling dimension represented in $\mathrm{span}(\mathcal P)$, provided $2\Delta<d$. Spin glass order can also
produce a divergent $\lambda_{\star}\sim n$. On the other hand, $\lambda_{\star}\sim \O(1)$ for large sets $\mathcal{P}$ gives evidence for the absence of local order.\par

\par 
It is useful to note that $\lambda_{\star}$ is the largest eigenvalue of the `correlation matrix' [$\langle O\rangle \coloneqq \Tr(\rho O)$]
\begin{equation}
C_{ab} = \frac12 \langle O_a O_b + O_bO_a\rangle -\langle O_a\rangle\langle O_b\rangle,
\label{eq:correlationmatrix}
\end{equation}
since $\hat{\vec u}^\top C\hat{\vec u} = \var{O_{\hat{\vec u}}}$. Henceforth, we assume $\rho$ acts on $n$ qubits and $\mathcal{P}$ consists of spatially $k$-local Paulis, with generalizations to other settings such as fermions being straightforward. $C$ is a real, symmetric, positive semidefinite $m\times m$ matrix with $m=\O(n)$, and moreover $\lambda_{\star}\leq m$ because $\Tr C \leq \sum_{a=1}^m \langle O_a^2\rangle = m$. \par 
The correlation matrix has long been used in quantum many-body physics to extract order parameters, parent Hamiltonians, and two-point correlation data from known quantum states~\cite{furukawa2006systematic,cheong2009correlation,munder2010correlation,PhysRevX.8.031029,qi2019determining,gjonbalaj2026unified,reilly2023optimal,carmi2018significance,boyd2022training,chincholi2025detecting,sandvik2026}.  In the language of principal component analysis (PCA), $O_\star$ is the first principal component of $C$~\cite{jolliffe2016principal}. PCA has been used to discover order parameters from classical spin configurations~\cite{wang2016discovering} and, more recently, to identify quantum phase transitions from randomized single-qubit measurements~\cite{ho2026unsupervised}; this work can be regarded in part as a formal treatment of this body of empirical work (see also Ref.~\cite{mariella2026order}). Though $C$ is a natural object of study, it has not yet been considered from a tomographic or learning-theoretic perspective. Our work provides a natural formulation of this tomographic problem and establishes new learning-theoretic guarantees. In particular, we design provably optimal protocols to learn $\lambda_{\star}$ and $O_{\star}$ to high accuracy. We demonstrate the practical feasibility of our protocols in quantum spin models and compare their performance with a recurrent neural network trained on identical measurement data. \par 
We measure the efficiency of a learning protocol by the number $t$ of copies of $\rho$ it requires, which we call the \textit{sample complexity}. As in statistical learning theory~\cite{wainwright2019high}, we seek both algorithms that succeed with few samples and lower bounds showing how many samples any algorithm must use. Our main results provide matching upper and lower bounds (up to log factors) on $t$ in terms of $n$. The sample complexity translates easily into constraints on classical numerical approaches (e.g. tensor networks or neural quantum states), where it counts expectation values evaluations. 

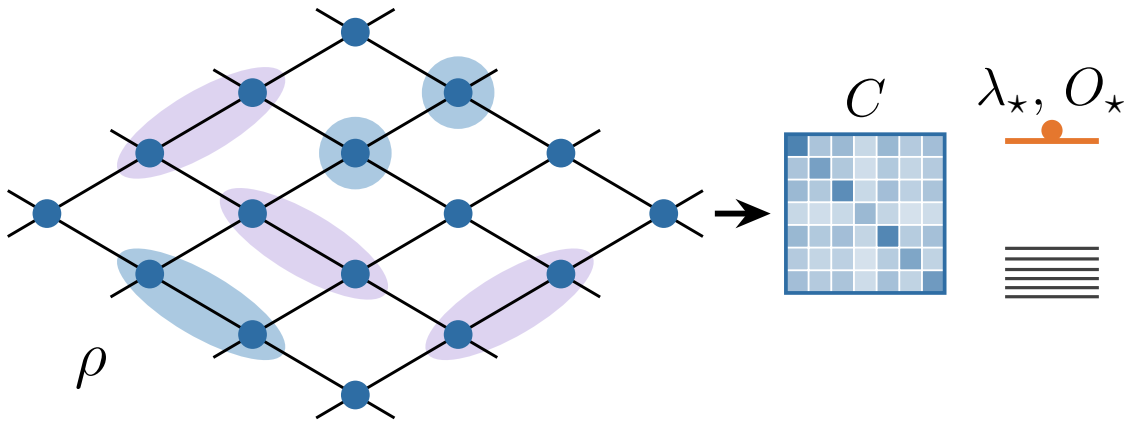
\begin{figure}[t]
\centering
\begin{tikzpicture}[font=\footnotesize,a/.style={-{Stealth[length=2.3mm,width=1.9mm]},line width=1.1pt},m/.style={font=\normalsize}]
\foreach \px/\py/\rot/\col in {-1.02/1.8/30.5/dflilac,-1.02/.6/149.5/dfsky,1.02/.6/30.5/dflilac,-.34/1/149.5/dflilac}
  \fill[\col,opacity=.85] (\px,\py) ellipse[x radius=.634,y radius=.21,rotate=\rot];
\foreach \pt in {(.68,2),(0,1.6)} \fill[dfsky,opacity=.85] \pt circle(.24);
\foreach \k in {0,...,3} \draw[line width=.55pt] ({-.259-.68*\k},{-.152+.4*\k}) -- ++(2.558,1.504) ({.259+.68*\k},{-.152+.4*\k}) -- ++(-2.558,1.504);
\foreach \i in {0,...,3} \foreach \j in {0,...,3} \fill[dfsteel] ({.68*(\i-\j)},{.4*(\i+\j)}) circle(.095);
\node[font=\large] at (-1.75,.18) {$\rho$};
\draw[a] (2.378,1.2) -- (2.748,1.2);
\begin{scope}[shift={(2.848,.675)},x=.15cm,y=.15cm]
  \fill[white] (0,0) rectangle (7,7);
  \foreach \o [count=\n from 0] in {.85,.40,.48,.27,.49,.36,.44,.40,.65,.38,.23,.37,.29,.36,
    .48,.38,.78,.26,.44,.32,.40,.27,.23,.26,.48,.29,.20,.24,
    .49,.37,.44,.29,.82,.35,.43,.36,.29,.32,.20,.35,.61,.30,
    .44,.36,.40,.24,.43,.30,.69}
    \fill[dfsteel,opacity=\o] ({int(\n/7)},{6-mod(\n,7)}) rectangle ++(1,1);
  \draw[white,line width=.35pt] (0,0) grid[step=1] (7,7);
  \draw[dfsteel,line width=.7pt] (0,0) rectangle (7,7);
  \node[m,anchor=base] at (3.5,7.8) {$C$};
\end{scope}
\foreach \y in {.65,.71,.77,.83,.9,.97} \draw[black!75,line width=.6pt] (4.298,\y) -- ++(.62,0);
\draw[dforange,line width=1.1pt] (4.298,1.68) -- ++(.62,0);
\fill[dforange] (4.608,1.75) circle(.07);
\node[m,anchor=base] at (4.608,1.92) {$\lambda_\star,\,O_\star$};
\end{tikzpicture}

\caption{\textit{\textbf{Dominant fluctuations.}}
An unknown quantum many-body state $\rho$ supports collective fluctuations of observables $O_{\vec u}=\sum_a u_a O_a$, constructed from local probes $O_a$. The dominant fluctuation $O_\star$ is the normalized combination with the largest variance, $\lambda_\star=\mathrm{Var}(O_\star)$. This optimization can be expressed in terms of the correlation matrix $C$, whose leading eigenpair determines $O_\star$ and $\lambda_\star$.}
\label{fig:schematic}
\end{figure}
\paragraph*{\textbf{Learning problem and main results.}} We split this learning problem into two formal tasks, \textit{detection} and \textit{discovery}, dealing with the dominant variance and dominant fluctuation, respectively. In both cases, we seek an efficient protocol in the sense of using as few copies and measurements of $\rho$ as possible, regarding classical post-processing as cheap. In \textit{detection}, we seek to decide whether there is an anomalously large dominant variance. Concretely, for constants $b,c>0$ and $0< \gamma\leq 1$, we assume that we are promised either
\begin{equation}\label{eq:detection}
    \lambda_{\star} \leq b\quad \text{or}\quad \lambda_{\star}\geq cn^\gamma,
\end{equation}
or put simply $\lambda_\star$ is either small or large, and we wish to distinguish which is true with high probability. In \textit{discovery}, the task is to find $O_{{\vec u}}=\sum_{a=1}^m u_aO_a$ with variance close to $\lambda_{\star}$; concretely, given $\delta>0$, under the promise
$\lambda_{\star}\geq c n^\gamma$, we seek a unit vector ${\vec u}$ for which 
\begin{equation}\label{eq:discovery}
    \var{O_{{\vec u}}}\geq (1-\delta)\lambda_{\star}
\end{equation}
with high probability. This discovery criterion is closely related to the \textit{excess reconstruction risk} in classical PCA, which measures the variance lost by using an estimated rather than the optimal principal component~\cite{reiss2020nonasymptotic}. \par 

We solve both tasks with learning protocols which are provably optimal for detection and optimal up to $\log n$ factors for discovery. We present main results next, leaving detailed proofs to the Supplemental Material~\cite{supp}.

\textbf{Main results. }Let $\eta$ denote a small tolerated failure probability. Then detection is solvable with
\begin{equation}\label{eq:detectionresult}
    \O\left(
    n^{1-\gamma}\log\frac{1}{\eta}
    \right)
\end{equation}
copies of $\rho$. Conversely, any detection protocol requires
$\Omega(n^{1-\gamma})$ copies, even if arbitrary
collective measurements are allowed. Thus the complexity of
detection is $\Theta(n^{1-\gamma})$. Moreover, there exists a discovery protocol involving only randomized single-site measurements using
\begin{equation}\label{eq:discoveryresult}
    \O\left(
    \frac{n^{1-\gamma}}{\delta^2}
    \log\frac{n}{\eta}
    \right)
\end{equation}
copies of $\rho$. Conversely, any discovery protocol requires
$\Omega(n^{1-\gamma}/\delta^2)$ copies, even with arbitrary collective measurements. Thus, at fixed $\eta$, the complexity of discovery is $\Theta(n^{1-\gamma}/\delta^2)$ up to $\log n$ factors. When $\gamma=1$, Eq.~\eqref{eq:discoveryresult} can be improved to $\O(\delta^{-2}\log(1/\eta))$, independent of $n$. Together, Eqs.~\eqref{eq:detectionresult} and \eqref{eq:discoveryresult} give an essentially complete characterization of the sample complexity of detection and discovery. The bounds are asymptotic in $n$, with dependence on fixed constants suppressed.\par 

A few aspects of our formulation deserve comment. First, detection only requires we identify whether or not an anomalously large dominant variance exists, and not an estimate of its magnitude, which is more difficult. If desired, however, an estimate of $\lambda_{\star}$ accurate up to $\delta \lambda_{\star}$ can be obtained as a byproduct of our discovery protocol. Second, while the operator $O_{\vec u}$ in Eq.~\eqref{eq:discovery} is not necessarily close to $O_{\star}$, we take the perspective that finding any operator with nearly maximal variance is a useful objective. Finally, our asymptotic statements implicitly refer to a sequence of states and operator sets of increasing size $n$. Experimentally, this scaling may be accessed either by preparing systems of increasing sizes or by studying nested subregions of a single many-body state. \par

Eqs.~\eqref{eq:detectionresult}-\eqref{eq:discoveryresult} capture the intuitive concept that stronger dominant fluctuations are easier to learn. Any anomalous
fluctuation ($\gamma>0$) can be detected and discovered with sublinear-in-$n$ sample
complexity, and extensive fluctuations ($\gamma=1$) require
only $\O(1)$ copies for detection or discovery. These can be remarkably efficient at large $n$, improving greatly over na\"ive approaches [see Supplemental Material~\cite{supp}]. We discuss the protocols and proof ideas in a subsequent section. We now examine what these bounds imply for familiar quantum many-body phenomena.

\paragraph*{\textbf{Applications}.} We now turn to applications in a variety of physical settings. 

\textit{SSB and LRO.} When a symmetry of a Hamiltonian is broken spontaneously in
the thermodynamic limit, degenerate ground
states (GS) appear. An order parameter is an operator that distinguishes the degenerate GSs, and it exhibits LRO in a suitably chosen GS~\cite{yang1962yang}. When $\mathcal P$ contains the local components of the order parameter, a symmetry-preserving state with LRO has $\lambda_\star\sim n$. Detecting these fluctuations and discovering an observable with nearly maximal variance requires only $\O(1)$ copies at fixed accuracy and success probability.
\par 
A subtlety arises in symmetry-broken states with short-range connected correlations, such as a fully polarized ferromagnet, for which $\lambda_\star=\O(1)$ despite nonzero local order. To address this complementary setting, we introduce the \textit{dominant mean}, $M_\star=\max_{\|\vec u\|=1}\langle O_{\vec u}\rangle^2$, and establish analogous learning guarantees in the Supplemental Material~\cite{supp}. When $M_\star\sim n^\gamma$, analogously defined detection and discovery tasks are achievable with $\O(n^{1-\gamma})$ copies of $\rho$, similar to learning the dominant fluctuation. Hence SSB can always be discovered with $\O(1)$ sample complexity. Together, these results provide a provably efficient approach to unsupervised order parameter learning without prior knowledge.

\textit{Quantum criticality.} In a quantum critical state, connected correlations of a local operator $O$ with scaling dimension $\Delta$ decay as $r^{-2\Delta}$. In $d$ spatial dimensions, the dominant variance scales as $\lambda_\star\sim n^{1-2\Delta/d}$ when $\Delta$ is the smallest positive scaling dimension represented in $\mathrm{span}(\mathcal P)$ and $2\Delta<d$. Our results then imply that detection is possible with $\O(n^{2\Delta/d})$ copies and discovery with $\O(n^{2\Delta/d}\log n)$ copies, at fixed accuracy and success probability. For example, the critical Ising model has lowest nonzero local scaling dimension $\Delta=1/8$, yielding $\lambda_\star\sim n^{3/4}$ and hence a complexity of $\O(n^{1/4}\log n)$ for discovery, consistent with our numerical results~\cite{supp}. Thus, our protocol offers a model-agnostic route to discovering lattice representatives of the most relevant local operators in critical states.

\textit{Disorder and glassiness.} In disordered magnets, the dominant collective fluctuation need not resemble a uniform or staggered magnetization, but may instead have a spatially irregular pattern determined by the disorder realization. For an Ising spin glass in a spin-flip-symmetric state, the connected covariance matrix coincides with the spin--spin correlation matrix, whose extensive eigenvalues characterize glassy long-range order. Remarkably, Ref.~\cite{sinova2000ergodicity} showed that multiple extensive eigenvalues signal replica-symmetry breaking, whereas a single extensive eigenvalue can occur without it. When $\lambda_\star\sim n$, our protocol can detect and discover the leading collective fluctuation with $\O(1)$ copies, without prior knowledge of its spatial structure. In an individual symmetry-broken glassy state, the frozen moment pattern is instead captured by the dominant mean, $M_\star=\sum_i\langle Z_i\rangle^2=nq_{\mathrm{EA}}$, where $q_{\mathrm{EA}}$ is the Edwards--Anderson order parameter. Our complementary protocols therefore enable unsupervised discovery of glassy order in either setting, although distinguishing replica-symmetry breaking itself requires resolving subleading eigenvalues.

\par 
\textit{Metrology.} The dominant fluctuation is also a natural quantity in the context of quantum metrology~\cite{shimizu2005detection,frowis2012measures,pezze2009entanglement,hyllus2012fisher,toth2012multipartite}. For a pure state, the quantum Fisher information (QFI) of $\rho$ with respect to $O_{\star}$ is $4\,\mathrm{Var}(O_{\star})=4\lambda_{\star}$~\cite{reilly2023optimal}. Hence $\lambda_{\star} \sim n^\gamma$ signals that $\rho$ has multipartite entanglement and could be metrologically useful for beyond--standard--quantum--limit sensing.\par 

\par 
\paragraph*{\textbf{Protocols and proof ideas.}} The key ingredients in our protocols and proofs~\cite{supp} are randomized measurements~\cite{elben2023randomized}, concentration inequalities~\cite{mitzenmacher2005probability,tropp2012user}, and the ability to measure many local operators simultaneously. 
Our learning protocols are motivated by the intuition that, if all $O_a\in\mathcal P$ commuted, we could measure them simultaneously, record two independent instances of measurement outcomes $\vec x,\vec x'$, and form $\frac12(\vec x-\vec x')(\vec x-\vec x')^\top$, an unbiased estimator of $C$. In reality, the $O_a$ need not commute, but due to locality their degree of anticommutation is small, and this protocol can proceed with randomized single-qubit measurements. We illustrate the essential ideas for $\mathcal P=\{X_i,Y_i,Z_i\mid i=1,\ldots,n\}$. On each qubit, we randomly choose to measure $X_i$, $Y_i$, or $Z_i$, recording the outcomes in a vector $\vec x$ whose unmeasured entries are set to zero~\cite{ho2026unsupervised}. Repeating this on an independent copy with independently chosen measurement bases and forming $\vec z=3(\vec x-\vec x')/\sqrt2$, we obtain
\begin{equation}\label{eq:Cplus2I}
    \mathbb E[\vec z\vec z^\top]=C+2I.
\end{equation}
Thus, $t$ copies, grouped into independent pairs, provide the unbiased estimator
\begin{equation}\label{eq:Cestimator}
    \widehat C=\frac2t\sum_{i=1}^{t/2}\vec z_i\vec z_i^\top-2I.
\end{equation}
Our protocols then compute the largest eigenvalue of $\widehat C$ for detection and its leading eigenvector for discovery. The extension to other local operator sets $\mathcal{P}$ is detailed in the Supplemental Material~\cite{supp}.

To establish the sample complexities, we use concentration inequalities to control the fluctuations of $\widehat C$ around $C$. For detection, scalar and matrix Chernoff bounds control the probabilities of false negatives and false positives, respectively, yielding the sample complexity in Eq.~\eqref{eq:detectionresult}. For discovery, a matrix Bernstein inequality gives, with probability at least $1-\eta$,
\begin{equation}\label{eq:matrixBernstein}
    \|\widehat C-C\|\lesssim
    \sqrt{\frac{n\lambda_\star}{t}
    \log\frac{n}{\eta}}
    +\frac nt\log\frac{n}{\eta}.
\end{equation}
Since $\widehat{\vec u}$ maximizes the variance estimated by $\widehat C$, its true variance satisfies
$\widehat{\vec u}^{\,\top}C\widehat{\vec u}\geq
\lambda_\star-2\|\widehat C-C\|$.
Requiring the error to be at most $\delta\lambda_\star/2$ establishes the complexity in Eq.~\eqref{eq:discoveryresult}.

Finally, the matching lower bounds follow from constructing states with markedly different dominant fluctuations that are nevertheless difficult to distinguish. For detection, it suffices to consider $\mathcal P=\{Z_1,\ldots,Z_n\}$ and compare the product state $|0^n\rangle$ with the weak superposition $|\psi_\epsilon\rangle=\sqrt{1-\epsilon}|0^n\rangle+\sqrt{\epsilon}|1^n\rangle$, where $\epsilon=\Theta(n^{\gamma-1})$. Their dominant variances are $0$ and $4\epsilon(1-\epsilon)n=\Theta(n^\gamma)$, respectively. Yet their $t$-copy trace distance is at most $\sqrt{t\epsilon}$, so the Holevo--Helstrom theorem implies that distinguishing them requires $t=\Omega(1/\epsilon)=\Omega(n^{1-\gamma})$ copies, even allowing arbitrary collective measurements. An analogous construction establishes the discovery lower bound, detailed in the Supplemental Material~\cite{supp}.

\paragraph*{\textbf{Numerical results}.}  Having established general-purpose learning protocols and worst-case guarantees, we now investigate the performance of our discovery protocol on ground states of quantum spin models. We first consider the 1d transverse-field Ising model (TFIM)
\begin{equation}
H=-\sum_{j=1}^{n-1}J_j Z_jZ_{j+1}
-g\sum_{j=1}^{n}h_j X_j
\end{equation}
with and without disorder. For the disorder-free case, we take $J_j=h_j=1$, while for the disordered model we take $J_j=e^{\xi_j}$ and $h_j=e^{\zeta_j}$, with $\xi_j,\zeta_j$ drawn independently and uniformly from $[-1,1]$. We adopt the single-site probe set $\mathcal P=\{X_j,Y_j,Z_j\}_{j=1}^n$ and simulate randomized Pauli measurements of the ground states according to the Born rule. From $t$ copies of the state, we construct the estimator in Eq.~\eqref{eq:Cestimator} and obtain the estimated dominant fluctuation $O_{\hat{\vec u}_t}\in \mathrm{span}(\mathcal{P})$. We quantify its accuracy through the \textit{discovery loss}
\begin{equation}
\mathcal L(t)=1-\left\langle
\frac{\mathrm{Var}_H(O_{\hat{\vec u}_t})}{\lambda_\star(H)}
\right\rangle,
\label{eq:discoveryL}
\end{equation}
where $\mathrm{Var}_H$ denotes variance in the ground state of $H$ and the average is over measurement bases and outcomes and, when applicable, disorder realizations and neural-network initializations. The true dominant variance $\lambda_\star$ is computed exactly for each $H$ and used solely to evaluate Eq.~\eqref{eq:discoveryL}.\par

The disorder-free TFIM provides a useful setting in which we can characterize the dominant fluctuations analytically. In the Supplemental Material~\cite{supp}, we prove that for the periodic TFIM in its symmetric ground state, a dominant fluctuation in the single-site operator set is the uniform $Z$ magnetization, $O_\star=n^{-1/2}\sum_j Z_j$, for all $g\geq0$. Moreover, we find that the dominant variance has the asymptotic behavior
\begin{equation}
\label{eq:lambdastar}
\lambda_\star=
\begin{cases}
n(1-g^2)^{1/4}+\O(1), & 0\leq g<1,\\
K_0 n^{3/4}+\O(1), & g=1,\\
\O(1), & g>1,
\end{cases}
\end{equation}
where $K_0\simeq1.05393$ involves the lattice-to-continuum matching constant~\cite{pfeuty1970one} for the spin field $\sigma$. These three regimes are representative of ferromagnetic, critical, and gapped paramagnetic phases more generally. In the ferromagnet, long-range order produces extensive fluctuations, while in the paramagnet, exponentially decaying correlations yield $\lambda_\star\sim \mathcal{O}(1)$. At criticality, the long-distance behavior of the lattice spin operator $Z_j$ is governed by the spin field $\sigma$ of the Ising conformal field theory (CFT), the most relevant nontrivial local scaling operator, with scaling dimension $\Delta_\sigma=1/8$. Its correlations decay algebraically as $\langle Z_0Z_r\rangle\sim r^{-2\Delta_\sigma}$, giving $\lambda_\star\sim n^{1-2\Delta_\sigma}=n^{3/4}$ upon summing over $r$. \par

\begin{figure}
    \centering    \includegraphics[width=\linewidth]{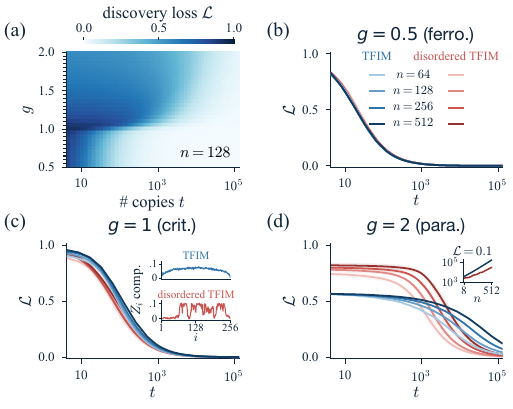}
\caption{\textit{\textbf{Learning dominant fluctuations.}} (a)
Discovery loss $\mathcal L(t)$ [Eq.~\eqref{eq:discoveryL}] in the disorder-free TFIM across transverse fields $0.5\leq g\leq2$.
(b)--(d) $\mathcal{L}(t)$ plotted for disorder-free (blue) and disordered (red) Ising models in the ferromagnetic ($g=0.5$), critical ($g=1$), and paramagnetic ($g=2$) regimes, respectively, for varying system sizes (shades). The inset in (c) shows representative spatial profiles of the $Z_j$ coefficients. The inset in (d) plots the number of copies required to reach $\mathcal L=0.1$ as a function of system size.
Shading indicates 95\% confidence intervals.}
    \label{fig:main}
\end{figure}

We now assess our learning protocol numerically on the TFIM. In Fig.~\ref{fig:main}a we plot $\mathcal{L}(t)$ across the TFIM phase diagram, revealing a strong dependence of learnability on the transverse field. In the ferromagnetic regime, about $t\sim 10^2$ copies suffice to achieve $\mathcal{L}=0.1$, regardless of system size~\cite{supp}, while the required $t$ grows at the critical point $g=1$ and in the paramagnet $g>1$, in agreement with the predictions of our theory. In the ferromagnetic, critical, and paramagnetic regimes, using Eq.~\eqref{eq:lambdastar}, our learning protocol has sample complexity upper bounded by $\O(1)$, $\O(n^{1/4}\log n)$, and $\O(n\log n)$, respectively. We investigate the system-size dependence further in the Supplemental Material~\cite{supp}, finding nearly size-independent $t$ required to achieve $\mathcal{L}=0.1$ in the ferromagnet, sublinear growth at $g=1$, and close to linear growth for $g>1$. This is consistent with our theory, though suggestive of better behavior than the upper bounds predict.
\par

In Figs.~\ref{fig:main}b--d, we plot $\mathcal{L}(t)$ for several system sizes in both the ordinary and disordered TFIM. In the ferromagnetic regime ($g=0.5$), the curves nearly collapse across the system sizes studied, with and without disorder. At criticality ($g=1$), the loss decreases more gradually, with modest dependence on system size. In the paramagnetic regime ($g=2$), we find that the pronounced dependence on system size expected for the ordinary TFIM also carries to the disordered TFIM. Interestingly, we find the disordered TFIM exhibits substantially faster improvement at larger $t$ [Fig.~\ref{fig:main}d, inset]. 
\par

We find that disorder can substantially affect the learning efficiency. While the dominant fluctuation in the ordinary TFIM is approximately uniform, disorder produces a spatially inhomogeneous dominant fluctuation [Fig.~\ref{fig:main}c, inset]. Interestingly, in the paramagnetic regime ($g=2,n=128$), the dominant variance increases by a factor of approximately $2.24$ from the ordinary to the disordered TFIM. Meanwhile the number of copies required to reach $\mathcal L=0.1$ decreases from approximately $4.47\times10^4$ to $1.03\times10^4$. Thus, the reduction in learning cost is larger than expected from the $1/\lambda_\star$ scaling suggested by our upper bounds. This points to structure in the physical models which can aid learning with our protocol, and raises the question of whether other unsupervised learning methods can exploit structure to improve learning efficiency.

\begin{figure}
    \centering    \includegraphics[width=\linewidth]{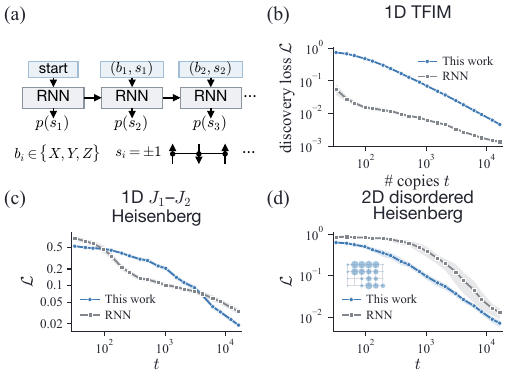}
\caption{\textit{\textbf{General-purpose protocol vs RNN.}}
(a) Schematic of an autoregressive recurrent neural network (RNN), which learns the probability distribution of measurement outcomes $\vec s$ conditioned on the local Pauli measurement bases $\vec b$.
(b)--(d) Discovery loss $\mathcal L(t)$ versus the number of copies $t$, comparing our protocol (blue) with the RNN (gray). We consider (b) the one-dimensional transverse-field Ising model, (c) the frustrated one-dimensional $J_1$--$J_2$ Heisenberg model, and (d) a disordered two-dimensional Heisenberg model. Both methods use the same randomized Pauli measurement records. Inset in (d) depicts a representative dominant fluctuation $O_\star=\sum_i u_{iX} X_i+ u_{iY}Y_i + u_{iZ} Z_i$, with dot areas $\propto\sum_a u_{ia}^2$.}
\label{fig:main2}
\end{figure}

To investigate whether this is the case, we compare our protocol with an unsupervised method employing a recurrent neural network (RNN) for quantum state tomography~\cite{carrasquilla2019reconstructing,smith2021efficient}. Specifically, we use a gated recurrent unit (GRU), a type of RNN, to learn the probability distribution of randomized Pauli measurement outcomes~\cite{cho2014learning}. Denoting the measurement bases and outcomes by $\vec b$ and $\vec s$, respectively, the RNN models the distribution autoregressively as
\begin{equation}
p_\theta(\vec s\mid\vec b)
=\prod_{j=1}^n p_\theta(s_j\mid \vec b_{\leq j},\vec s_{<j}),
\end{equation}
where $\theta$ denotes the network parameters. We train the RNN by maximizing $\sum_{r}\log p_\theta(\vec s^{(r)}\mid\vec b^{(r)})$ over the training measurement records. Once trained, the network generates new, synthetic measurement outcomes by sampling sequentially from its learned conditional probabilities, for randomly chosen local Pauli bases. Using these generated records and the network's conditional probabilities, we estimate the one- and two-point Pauli correlations, construct the correlation matrix, and extract its leading eigenvector as the learned dominant fluctuation. For each quantum state, we fit a separate RNN using the same $t$ measurement records as our protocol, including the $20\%$ reserved for validation. We evaluate both methods using the discovery loss in Eq.~\eqref{eq:discoveryL}; implementation details are given in the Supplemental Material~\cite{supp}.

\par 

In Fig.~\ref{fig:main2}b, we find that the RNN outperforms our general-purpose protocol for the TFIM, particularly in the low $t$ regime. This advantage suggests that the RNN can exploit structure in these states to reduce the number of copies needed for discovery. One possible explanation is that our protocol is agnostic to the structure of the quantum many-body state, whereas RNNs have inductive biases making them well-suited to representing 1D quantum many-body states. It is known that the critical TFIM can be represented to good accuracy by a matrix product state (MPS) with bond dimension growing as a slow power of system size; in turn, MPS can be represented by RNNs with linear overhead~\cite{wu2023tensor}. Precise similarities between RNNs and MPS have also emerged in recent works~\cite{yang2024can,lu2026information}. In general, the inductive biases of neural architectures may provide avenues for improving upon our general-purpose algorithm for specific physical systems. However, such improvements are still limited by our rigorous lower bounds~\cite{supp}. \par 

To test whether the improved performance of the RNN extends beyond the TFIM, we turn to frustrated quantum magnets with more complex (i.e., non-free-fermion) ground states. We consider Heisenberg Hamiltonians 
\begin{equation}
H=\sum_{(i,j)}J_{ij}\vec S_i\cdot\vec S_j,
\end{equation}
with spin $1/2$. Specifically, we study a one-dimensional $J_1$--$J_2$ model with nearest- and next-nearest-neighbor interactions and a two-dimensional model with disordered nearest-neighbor exchange couplings. For the former, using the same RNN architecture, we find that the RNN does not always outperform our protocol [Fig.~\ref{fig:main2}c], while for the latter, we find that our protocol outperforms the RNN [Fig.~\ref{fig:main2}d]. This numerical experiment illustrates that the RNN can achieve substantial improvements in learning efficiency, but such improvements depend on the physical system. Our protocol, on the other hand, comes with rigorous guarantees on performance for arbitrary quantum states.

\paragraph*{\textbf{Hierarchy of fluctuation learning tasks.}}
So far, we have focused on the dominant fluctuation, which is determined by connected two-point correlations. It is natural to ask whether our detection and discovery tasks can be generalized to connected correlations of other orders. For our set of observables $\mathcal P$, we define the $j$-point correlation tensor
\begin{equation}
C_{a_1\ldots a_j}
=\left\langle O_{\{a_1}\cdots O_{a_j\}}\right\rangle_{\mathrm c},
\label{eq:Ctensor_main}
\end{equation}
where $\mathrm c$ denotes the connected piece and $\{\cdots\}$ denotes symmetrization of indices. We define the dominant strength at order $j$ by
\begin{equation}
\lambda_\star
=\max_{\|\hat{\vec u}\|=1}
\sum_{a_1,\ldots,a_j}
C_{a_1\ldots a_j}\hat u_{a_1}\cdots\hat u_{a_j},
\label{eq:hierarchy_objective}
\end{equation}
with the corresponding dominant observable $O_\star=\sum_a\hat u_a^\star O_a$, where $\hat{\vec u}^\star$ is a maximizing vector. The case $j=2$ reduces to the dominant fluctuation studied throughout this work, while $j=1$ concerns observables with large expectation values and $j>2$ concerns higher-order correlations. We can formulate detection and discovery tasks for each $j$, as detailed in the Supplemental Material~\cite{supp}. Interestingly, while the first two cases admit efficient learning protocols, we find that discovery at $j=3$ is computationally hard in the worst case.

\par 

We first consider $j=1$, which provides a complementary approach to discovering spontaneous symmetry breaking. Let $\vec\mu=(\langle O_1\rangle,\ldots,\langle O_m\rangle)$ and define the \textit{dominant mean}
\begin{equation}
M_\star=\max_{\|\hat{\vec u}\|=1}\langle O_{\hat{\vec u}}\rangle^2
=\|\vec\mu\|^2.
\end{equation}
The distinction between the dominant mean and variance is physically important: in a symmetric ground state exhibiting long-range order, such as a ferromagnetic cat state, the dominant variance can be extensive while the mean vanishes. By contrast, a symmetry-breaking field can select a polarized state with $M_\star\sim n$ but $\lambda_\star=\O(1)$. In the Supplemental Material~\cite{supp}, we establish analogous detection and discovery protocols for the dominant mean. When $M_\star\sim n^\gamma$, detection has optimal worst-case sample complexity $\Theta(n^{1-\gamma})$, while discovery requires at most $\O(n^{1-\gamma}/\delta)$ copies, at fixed success probability. Thus, combining the two protocols allows us to efficiently discover symmetry-breaking order in both symmetric and symmetry-broken states.
\par

We now turn to $j=3$, where the computational difficulty changes fundamentally. While discovery at $j=2$ reduces to finding the leading eigenvector of a matrix, at third order we must maximize a cubic form over the unit sphere,
\begin{equation}
\lambda_\star=\max_{\|\hat{\vec u}\|=1}
\sum_{abc}C_{abc}\hat u_a\hat u_b\hat u_c.
\end{equation}
This is mathematically equivalent to the ground-state optimization problem of a spherical $p=3$ spin glass, whose energy landscape can exhibit many competing local minima~\cite{kirkpatrick1987dynamics,crisanti1992spherical}. In the Supplemental Material~\cite{supp}, we prove that, under the Satisfiability Hypothesis~\cite{stearns1990power}, finding an observable achieving even a fixed fraction $(1-\delta)$ of $\lambda_\star$ above is computationally hard in the worst case. Remarkably, this holds even when $C_{abc}$ is explicitly provided to the algorithm, and even for diagonal mixed states with a commuting probe set $\mathcal{P}$. This hardness stems from the hardness of higher-order tensor problems~\cite{hillar2013most,harrow2013testing}.
\par 

Taken together, these results reveal a hierarchy of learning tasks in which $j=2$, our main focus, occupies a special position. Both $j=1$ and $j=2$ admit efficient detection and discovery protocols with rigorous sample-complexity guarantees. At $j=3$, however, even the classical optimization problem becomes computationally hard in the worst case. Thus, $j=2$ is the lowest-order case that captures nontrivial collective physics while remaining efficiently learnable for arbitrary quantum states. An interesting open question is whether higher-order fluctuations can nevertheless be learned efficiently in physically structured settings, such as quantum critical states, where three-point correlations encode structure constants of the underlying CFT.
\par 

\paragraph*{\textbf{Discussion.}}
A central challenge in quantum many-body physics is to identify the collective phenomena exhibited by a state without knowing in advance what observables to look for. We have shown that this problem admits a rigorous and remarkably efficient approach: dominant collective fluctuations can be discovered directly from randomized local measurements, without knowledge of the Hamiltonian or an assumed order parameter. Our results establish nearly optimal sample-complexity bounds, showing that long-range order can be discovered with $\O(1)$ copies, while at quantum criticality the required resources reflect the scaling dimensions of local operators. Beyond these guarantees, our numerical results reveal that neural networks can exploit additional structure in physical states to achieve substantially greater learning efficiency, suggesting opportunities for algorithms that combine physical inductive biases with rigorous guarantees. We have also identified a computational boundary in the hierarchy of collective correlations, with efficient learning at second order giving way to worst-case hardness at third order. Together, these results establish a foundation for discovering the organizing collective observables of quantum matter from measurements alone, opening a route toward identifying phases and phenomena without presupposing their order parameters.

\begin{acknowledgments}
\textit{Acknowledgments.} We gratefully acknowledge Jason Alicea, Leon Balents, Hsin-Yuan Huang, Andrew Ma, Nandagopal Manoj, Daniel Ranard, and Zack Weinstein for helpful discussions. We thank Andrew Ma for comments on a draft. We acknowledge OpenAI's Codex and GPT $\leq 6$ for coding assistance and elements of proofs, including lower bound arguments, $j=3$ hardness, and spin chain calculations in the Supplemental Material. The formulation, proof strategies, and writing are the author's. The author takes full responsibility for the manuscript’s content,
results, and conclusions. We acknowledge funding provided by the Institute for Quantum Information and Matter, an NSF Physics Frontiers Center (NSF Grant PHY-2317110). 
\end{acknowledgments}

\nocite{beccaria2007evidence,castellani2005pedestrians,
cifuentes2026complexity,helstrom1969quantum,hiai1981sufficiency,
hinsche2025efficient,horn2012matrix,kosterlitz1976spherical,
mcdiarmid1989bounded,mithardness2026sh,miyao2016quantum,
openai2026eth,smale2006online}
\bibliography{bib}

@article{pezze2009entanglement,
  title={Entanglement, nonlinear dynamics, and the Heisenberg limit},
  author={Pezz{\'e}, Luca and Smerzi, Augusto},
  journal={Physical review letters},
  volume={102},
  number={10},
  pages={100401},
  year={2009},
  publisher={APS},
  url={doi.org/10.1103/PhysRevLett.102.100401}
}

@article{frowis2012measures,
  title={Measures of macroscopicity for quantum spin systems},
  author={Fr{\"o}wis, Florian and D{\"u}r, Wolfgang},
  journal={New Journal of Physics},
  volume={14},
  number={9},
  pages={093039},
  year={2012},
  publisher={IOP Publishing},
  url={https://iopscience.iop.org/article/10.1088/1367-2630/14/9/093039}
}

@inproceedings{aaronson2018shadow,
  title={Shadow tomography of quantum states},
  author={Aaronson, Scott},
  booktitle={Proceedings of the 50th annual ACM SIGACT symposium on theory of computing},
  pages={325--338},
  year={2018},
  url={https://dl.acm.org/doi/10.1145/3188745.3188802}
}

@article{elben2023randomized,
  title={The randomized measurement toolbox},
  author={Elben, Andreas and Flammia, Steven T and Huang, Hsin-Yuan and Kueng, Richard and Preskill, John and Vermersch, Beno{\^\i}t and Zoller, Peter},
  journal={Nature Reviews Physics},
  volume={5},
  number={1},
  pages={9--24},
  year={2023},
  publisher={Nature Publishing Group UK London},
  url={https://www.nature.com/articles/s42254-022-00535-2}
}

@book{horn2012matrix,
  title={Matrix analysis},
  author={Horn, Roger A and Johnson, Charles R},
  year={2012},
  publisher={Cambridge university press},
  url={https://www.cambridge.org/core/books/matrix-analysis/9CF2CB491C9E97948B15FAD835EF9A8B}
}

@article{hiai1981sufficiency,
  title={Sufficiency, KMS condition and relative entropy in von Neumann algebras},
  author={Hiai, Fumio and Ohya, Masanori and Tsukada, Makoto},
  journal={Pacific Journal of Mathematics},
  volume={96},
  number={1},
  pages={99--109},
  year={1981},
  publisher={Mathematical Sciences Publishers},
  url={https://projecteuclid.org/journals/pacific-journal-of-mathematics/volume-96/issue-1/Sufficiency-KMS-condition-and-relative-entropy-in-von-Neumann-algebras/pjm/1102734949.full}
}

@article{helstrom1969quantum,
  title={Quantum detection and estimation theory},
  author={Helstrom, Carl W},
  journal={Journal of statistical physics},
  volume={1},
  number={2},
  pages={231--252},
  year={1969},
  publisher={Springer},
  url={https://link.springer.com/article/10.1007/BF01007479}
}

@article{tropp2012user,
  title={User-friendly tail bounds for sums of random matrices},
  author={Tropp, Joel A},
  journal={Foundations of computational mathematics},
  volume={12},
  number={4},
  pages={389--434},
  year={2012},
  publisher={Springer},
  url={https://link.springer.com/article/10.1007/s10208-011-9099-z}
}

@article{stearns1990power,
  author  = {Stearns, Richard E. and Hunt, III, Harry B.},
  title   = {Power indices and easier hard problems},
  journal = {Mathematical Systems Theory},
  volume  = {23},
  number  = {4},
  pages   = {209--225},
  year    = {1990},
  doi     = {10.1007/BF02090776}
}

@article{harrow2013testing,
  author        = {Harrow, Aram W. and Montanaro, Ashley},
  title         = {Testing Product States, Quantum {Merlin--Arthur}
                   Games and Tensor Optimization},
  journal       = {Journal of the ACM},
  volume        = {60},
  number        = {1},
  pages         = {3:1--3:43},
  year          = {2013},
  doi           = {10.1145/2432622.2432625},
  eprint        = {1001.0017},
  archivePrefix = {arXiv},
  primaryClass  = {quant-ph}
}

@misc{openai2026eth,
  author = {{OpenAI}},
  title = {The Exponential Time Hypothesis is False},
  year = {2026},
  note = {Preprint, October 25, 2026},
  url = {https://github.com/openai/math/tree/main/preprints/The-Exponential-Time-Hypothesis-is-False-October-25-2026}
}

@article{kosterlitz1976spherical,
  author = {Kosterlitz, J. M. and Thouless, D. J.
            and Jones, R.},
  title = {Spherical Model of a Spin-Glass},
  journal = {Phys. Rev. Lett.},
  volume = {36},
  pages = {1217--1220},
  year = {1976},
  doi = {10.1103/PhysRevLett.36.1217}
}

@article{kirkpatrick1987dynamics,
  author = {Kirkpatrick, T. R. and Thirumalai, D.},
  title = {Dynamics of the Structural Glass Transition
           and the {$p$}-Spin-Interaction Spin-Glass Model},
  journal = {Phys. Rev. Lett.},
  volume = {58},
  pages = {2091--2094},
  year = {1987},
  doi = {10.1103/PhysRevLett.58.2091}
}

@article{crisanti1992spherical,
  author = {Crisanti, A. and Sommers, H.-J.},
  title = {The Spherical {$p$}-Spin Interaction Spin
           Glass Model: The Statics},
  journal = {Z. Phys. B},
  volume = {87},
  pages = {341--354},
  year = {1992},
  doi = {10.1007/BF01309287}
}

@article{castellani2005pedestrians,
  author = {Castellani, Tommaso and Cavagna, Andrea},
  title = {Spin-Glass Theory for Pedestrians},
  journal = {J. Stat. Mech.},
  volume = {2005},
  pages = {P05012},
  year = {2005},
  doi = {10.1088/1742-5468/2005/05/P05012}
}

@misc{mithardness2026sh,
  author = {{MIT Hardness Group} and Brunner, Josh
            and Demaine, Erik D. and Frei, Fabian
            and Gomez, Timothy and Hecher, Markus
            and Li, Jeffery and Lynch, Jayson},
  title = {{ETH} is Dead, Long Live {SH}},
  year = {2026},
  eprint = {2611.02650},
  archivePrefix = {arXiv},
  primaryClass = {cs.CC}
}

@article{hillar2013most,
  author        = {Hillar, Christopher J. and Lim, Lek-Heng},
  title         = {Most Tensor Problems Are {NP}-Hard},
  journal       = {Journal of the ACM},
  volume        = {60},
  number        = {6},
  pages         = {45:1--45:39},
  year          = {2013},
  doi           = {10.1145/2512329},
  eprint        = {0911.1393},
  archivePrefix = {arXiv},
  primaryClass  = {cs.CC}
}

@article{sinova2000ergodicity,
  author = {Sinova, Jairo and Canright, Geoff and MacDonald, A. H.},
  title = {Nature of Ergodicity Breaking in Ising Spin Glasses as Revealed by Correlation Function Spectral Properties},
  journal = {Physical Review Letters},
  volume = {85},
  pages = {2609--2612},
  year = {2000},
  doi = {10.1103/PhysRevLett.85.2609}
}

@article{carrasquilla2019reconstructing,
  title   = {Reconstructing quantum states with generative models},
  author  = {Carrasquilla, Juan and Torlai, Giacomo and Melko, Roger G. and Aolita, Leandro},
  journal = {Nature Machine Intelligence},
  volume  = {1},
  pages   = {155--161},
  year    = {2019},
  doi     = {10.1038/s42256-019-0028-1}
}

@article{yang2024can,
  title={When can classical neural networks represent quantum states?},
  author={Yang, Tai-Hsuan and Soleimanifar, Mehdi and Bergamaschi, Thiago and Preskill, John},
  journal={arXiv preprint arXiv:2410.23152},
  year={2024}
}

@article{lu2026information,
  title={Information-Theoretic Scaling Laws of Neural Quantum States},
  author={Lu, Yiming and Bharadwaj, Sriram and Rathore, Dikshant and Luo, Di},
  journal={arXiv preprint arXiv:2603.23468},
  year={2026}
}

@article{wu2023tensor,
  title={From tensor-network quantum states to tensorial recurrent neural networks},
  author={Wu, Dian and Rossi, Riccardo and Vicentini, Filippo and Carleo, Giuseppe},
  journal={Physical Review Research},
  volume={5},
  number={3},
  pages={L032001},
  year={2023},
  publisher={APS}
}

@article{smith2021efficient,
  title   = {Efficient Quantum State Sample Tomography with Basis-Dependent Neural Networks},
  author  = {Smith, Alistair W. R. and Gray, Johnnie and Kim, M. S.},
  journal = {PRX Quantum},
  volume  = {2},
  pages   = {020348},
  year    = {2021},
  doi     = {10.1103/PRXQuantum.2.020348}
}

@inproceedings{cho2014learning,
  title     = {Learning Phrase Representations using {RNN} Encoder--Decoder for Statistical Machine Translation},
  author    = {Cho, Kyunghyun and van Merri{\"e}nboer, Bart and Gulcehre, Caglar and Bahdanau, Dzmitry and Bougares, Fethi and Schwenk, Holger and Bengio, Yoshua},
  booktitle = {Proceedings of the 2014 Conference on Empirical Methods in Natural Language Processing ({EMNLP})},
  pages     = {1724--1734},
  year      = {2014},
  publisher = {Association for Computational Linguistics},
  doi       = {10.3115/v1/D14-1179}
}

@article{PhysRevX.8.031029,
  title = {Computational Inverse Method for Constructing Spaces of Quantum Models from Wave Functions},
  author = {Chertkov, Eli and Clark, Bryan K.},
  journal = {Phys. Rev. X},
  volume = {8},
  issue = {3},
  pages = {031029},
  numpages = {12},
  year = {2018},
  month = {Jul},
  publisher = {American Physical Society},
  doi = {10.1103/PhysRevX.8.031029},
  url = {https://link.aps.org/doi/10.1103/PhysRevX.8.031029}
}

@article{beccaria2007evidence,
  title={Evidence for a floating phase of the transverse ANNNI model at high frustration},
  author={Beccaria, Matteo and Campostrini, Massimo and Feo, Alessandra},
  journal={Physical Review B—Condensed Matter and Materials Physics},
  volume={76},
  number={9},
  pages={094410},
  year={2007},
  publisher={APS}
}

@incollection{mcdiarmid1989bounded,
  author    = {McDiarmid, Colin},
  title     = {On the Method of Bounded Differences},
  booktitle = {Surveys in Combinatorics, 1989},
  editor    = {Siemons, J.},
  series    = {London Mathematical Society Lecture Note Series},
  volume    = {141},
  pages     = {148--188},
  publisher = {Cambridge University Press},
  year      = {1989},
  doi       = {10.1017/CBO9781107359949.008}
}

@article{sandvik2026,
  title = {Using operator covariance to disentangle scaling dimensions in lattice models},
  author = {Sandvik, Anders W.},
  journal = {Phys. Rev. E},
  volume = {114},
  issue = {2},
  pages = {024146},
  numpages = {20},
  year = {2026},
  month = {Aug},
  publisher = {American Physical Society},
  doi = {10.1103/jq2v-wjkf},
  url = {https://link.aps.org/doi/10.1103/jq2v-wjkf}
}

@article{ho2026unsupervised,
  title={Unsupervised framework for identifying diverse quantum phase transitions using classical shadow tomography},
  author={Ho, Chi-Ting and Wang, Daw-Wei},
  journal={Physical Review B},
  volume={113},
  number={15},
  pages={155139},
  year={2026},
  publisher={APS}
}

@article{jolliffe2016principal,
  author  = {Jolliffe, Ian T. and Cadima, Jorge},
  title   = {Principal component analysis: a review and recent developments},
  journal = {Philosophical Transactions of the Royal Society A},
  volume  = {374},
  number  = {2065},
  pages   = {20150202},
  year    = {2016},
  doi     = {10.1098/rsta.2015.0202}
}

@article{reiss2020nonasymptotic,
  author  = {Rei{\ss}, Markus and Wahl, Martin},
  title   = {Nonasymptotic Upper Bounds for the Reconstruction Error of {PCA}},
  journal = {The Annals of Statistics},
  volume  = {48},
  number  = {2},
  pages   = {1098--1123},
  year    = {2020},
  doi     = {10.1214/19-AOS1839}
}

@book{wainwright2019high,
  author    = {Wainwright, Martin J.},
  title     = {High-Dimensional Statistics: A Non-Asymptotic Viewpoint},
  publisher = {Cambridge University Press},
  year      = {2019},
  doi       = {10.1017/9781108627771}
}

@article{reilly2023optimal,
  title={Optimal generators for quantum sensing},
  author={Reilly, Jarrod T and Wilson, John Drew and J{\"a}ger, Simon B and Wilson, Christopher and Holland, Murray J},
  journal={Physical Review Letters},
  volume={131},
  number={15},
  pages={150802},
  year={2023},
  publisher={APS},
  url={https://journals.aps.org/prl/abstract/10.1103/PhysRevLett.131.150802}
}

@article{henley2014density,
  title={Density-matrix based numerical methods for discovering order and correlations in interacting systems},
  author={Henley, Christopher L and Changlani, Hitesh J},
  journal={Journal of Statistical Mechanics: Theory and Experiment},
  volume={2014},
  number={11},
  pages={P11002},
  year={2014},
  publisher={IOP Publishing and SISSA},
  url={https://doi.org/10.1088/1742-5468/2014/11/P11002}
}

@article{munder2010correlation,
  title={Correlation density matrices for one-dimensional quantum chains based on the density matrix renormalization group},
  author={M{\"u}nder, W and Weichselbaum, A and Holzner, A and Delft, Jan von and Henley, CL},
  journal={New Journal of Physics},
  volume={12},
  number={7},
  pages={075027},
  year={2010},
  url={https://iopscience.iop.org/article/10.1088/1367-2630/12/7/075027}
}

@article{gjonbalaj2026unified,
  title={Unified Probe of Quantum Chaos and Ergodicity from Hamiltonian Learning},
  author={Gjonbalaj, Nik O and Kokail, Christian and Yelin, Susanne F and Choi, Soonwon},
  journal={arXiv preprint arXiv:2603.04486},
  year={2026}
}

@article{miles2023machine,
  title={Machine learning discovery of new phases in programmable quantum simulator snapshots},
  author={Miles, Cole and Samajdar, Rhine and Ebadi, Sepehr and Wang, Tout T and Pichler, Hannes and Sachdev, Subir and Lukin, Mikhail D and Greiner, Markus and Weinberger, Kilian Q and Kim, Eun-Ah},
  journal={Physical Review Research},
  volume={5},
  number={1},
  pages={013026},
  year={2023},
  publisher={APS},
  url={https://journals.aps.org/prresearch/abstract/10.1103/PhysRevResearch.5.013026}
}

@article{van2017learning,
  title={Learning phase transitions by confusion},
  author={Van Nieuwenburg, Evert PL and Liu, Ye-Hua and Huber, Sebastian D},
  journal={Nature Physics},
  volume={13},
  number={5},
  pages={435--439},
  year={2017},
  publisher={Nature Publishing Group UK London},
  url={https://www.nature.com/articles/nphys4037}
}

@article{carrasquilla2017machine,
  title={Machine learning phases of matter},
  author={Carrasquilla, Juan and Melko, Roger G},
  journal={Nature Physics},
  volume={13},
  number={5},
  pages={431--434},
  year={2017},
  publisher={Nature Publishing Group UK London},
  url={https://www.nature.com/articles/nphys4035}
}

@article{yang1962yang,
  title = {Concept of Off-Diagonal Long-Range Order and the Quantum Phases of Liquid He and of Superconductors},
  author = {Yang, C. N.},
  journal = {Rev. Mod. Phys.},
  volume = {34},
  issue = {4},
  pages = {694--704},
  numpages = {0},
  year = {1962},
  month = {Oct},
  publisher = {American Physical Society},
  doi = {10.1103/RevModPhys.34.694},
  url = {https://link.aps.org/doi/10.1103/RevModPhys.34.694}
}

@article{hu2017discovering,
  title={Discovering phases, phase transitions, and crossovers through unsupervised machine learning: A critical examination},
  author={Hu, Wenjian and Singh, Rajiv RP and Scalettar, Richard T},
  journal={Physical Review E},
  volume={95},
  number={6},
  pages={062122},
  year={2017},
  publisher={APS},
  url={https://journals.aps.org/pre/abstract/10.1103/PhysRevE.95.062122}
}

@article{gaggioli2025electronic,
  title={Electronic crystals and quasicrystals in semiconductor quantum wells: an AI-powered discovery},
  author={Gaggioli, Filippo and Graham, Pierre-Antoine and Fu, Liang},
  journal={arXiv preprint arXiv:2512.10909},
  year={2025},
  url={https://arxiv.org/abs/2512.10909}
}

@inproceedings{o2016efficient,
  title={Efficient quantum tomography},
  author={O'Donnell, Ryan and Wright, John},
  booktitle={Proceedings of the forty-eighth annual ACM symposium on Theory of Computing},
  pages={899--912},
  year={2016},
  url={https://dl.acm.org/doi/10.1145/2897518.2897544}
}

@article{hyllus2012fisher,
  title={Fisher information and multiparticle entanglement},
  author={Hyllus, Philipp and Laskowski, Wies{\l}aw and Krischek, Roland and Schwemmer, Christian and Wieczorek, Witlef and Weinfurter, Harald and Pezz{\'e}, Luca and Smerzi, Augusto},
  journal={Physical Review A—Atomic, Molecular, and Optical Physics},
  volume={85},
  number={2},
  pages={022321},
  year={2012},
  publisher={APS},
  url={https://journals.aps.org/pra/abstract/10.1103/PhysRevA.85.022321}
}

@article{toth2012multipartite,
  title={Multipartite entanglement and high-precision metrology},
  author={T{\'o}th, G{\'e}za},
  journal={Physical Review A—Atomic, Molecular, and Optical Physics},
  volume={85},
  number={2},
  pages={022322},
  year={2012},
  publisher={APS},
  url={https://journals.aps.org/pra/abstract/10.1103/PhysRevA.85.022322}
}

@article{wang2016discovering,
  title={Discovering phase transitions with unsupervised learning},
  author={Wang, Lei},
  journal={Physical Review B},
  volume={94},
  number={19},
  pages={195105},
  year={2016},
  publisher={APS},
  url={https://journals.aps.org/prb/abstract/10.1103/PhysRevB.94.195105}
}

@article{qi2019determining,
  title={Determining a local Hamiltonian from a single eigenstate},
  author={Qi, Xiao-Liang and Ranard, Daniel},
  journal={Quantum},
  volume={3},
  pages={159},
  year={2019},
  publisher={Verein zur F{\"o}rderung des Open Access Publizierens in den Quantenwissenschaften},
  url={https://quantum-journal.org/papers/q-2019-07-08-159/}
}

@article{shimizu2005detection,
  title={Detection of macroscopic entanglement by correlation of local observables},
  author={Shimizu, Akira and Morimae, Tomoyuki},
  journal={Physical review letters},
  volume={95},
  number={9},
  pages={090401},
  year={2005},
  publisher={APS},
  url={https://journals.aps.org/prl/abstract/10.1103/PhysRevLett.95.090401}
}

@article{huang2020predicting,
  title={Predicting many properties of a quantum system from very few measurements},
  author={Huang, Hsin-Yuan and Kueng, Richard and Preskill, John},
  journal={Nature Physics},
  volume={16},
  number={10},
  pages={1050--1057},
  year={2020},
  publisher={Nature Publishing Group UK London},
  url={https://www.nature.com/articles/s41567-020-0932-7}
}

@article{mariella2026order,
  author  = {Mariella, Nicola and Murphy, Tara and
             Di Marcantonio, Francesco and Najafi, Khadijeh and
             Vallecorsa, Sofia and Zhuk, Sergiy and Rico, Enrique},
  title   = {Order Parameter Discovery for Quantum Many-Body Systems},
  journal = {Quantum},
  volume  = {10},
  pages   = {2217},
  year    = {2026},
  doi     = {10.22331/q-2026-09-29-2217}
}

@article{chincholi2025detecting,
  author  = {Chincholi, Aditya and Capponi, Sylvain and Alet, Fabien},
  title   = {Detecting the largest correlations for many-body systems
             using the correlation density matrix:
             A quantum Monte Carlo approach},
  journal = {Phys. Rev. B},
  volume  = {113},
  pages   = {035122},
  year    = {2026},
  doi     = {10.1103/fn6m-fbw2}
}

@article{cheong2009correlation,
  title={Correlation density matrix: An unbiased analysis of exact diagonalizations},
  author={Cheong, Siew-Ann and Henley, Christopher L},
  journal={Physical Review B—Condensed Matter and Materials Physics},
  volume={79},
  number={21},
  pages={212402},
  year={2009},
  publisher={APS},
  url={https://journals.aps.org/prb/abstract/10.1103/PhysRevB.79.212402}
}

@article{mitzenmacher2005probability,
  title={Probability and computing},
  author={Mitzenmacher, Michael and Upfal, Eli},
  journal={Cambridge University},
  year={2005}
}

@article{miyao2016quantum,
  title={Quantum Griffiths inequalities},
  author={Miyao, Tadahiro},
  journal={Journal of statistical physics},
  volume={164},
  number={2},
  pages={255--303},
  year={2016},
  publisher={Springer},
  url={https://doi.org/10.1007/s10955-016-1546-4}
}

@article{boyd2022training,
  title={Training variational quantum circuits with CoVaR: Covariance root finding with classical shadows},
  author={Boyd, Gregory and Koczor, B{\'a}lint},
  journal={Physical Review X},
  volume={12},
  number={4},
  pages={041022},
  year={2022},
  publisher={APS},
  url={https://journals.aps.org/prx/abstract/10.1103/PhysRevX.12.041022}
}

@article{carmi2018significance,
  title={On the significance of the quantum mechanical covariance matrix},
  author={Carmi, Avishy and Cohen, Eliahu},
  journal={Entropy},
  volume={20},
  number={7},
  pages={500},
  year={2018},
  publisher={MDPI},
  url={https://doi.org/10.3390/e20070500}
}

@article{smale2006online,
  title={Online learning algorithms},
  author={Smale, Steve and Yao, Yuan},
  journal={Foundations of computational mathematics},
  volume={6},
  number={2},
  pages={145--170},
  year={2006},
  publisher={Springer}
}

@article{cifuentes2026complexity,
  title={Complexity of detecting large coefficients in the Pauli basis},
  author={Cifuentes, Santiago},
  journal={arXiv preprint arXiv:2606.19545},
  year={2026}
}

@article{hinsche2025efficient,
  title={Efficient distributed inner-product estimation via pauli sampling},
  author={Hinsche, Marcel and Ioannou, Marios and Jerbi, Sofiene and Leone, Lorenzo and Eisert, Jens and Carrasco, Jose},
  journal={PRX Quantum},
  volume={6},
  number={3},
  pages={030354},
  year={2025},
  publisher={APS}
}

@article{pfeuty1970one,
  title={The one-dimensional Ising model with a transverse field},
  author={Pfeuty, Pierre},
  journal={ANNALS of Physics},
  volume={57},
  number={1},
  pages={79--90},
  year={1970},
  publisher={Elsevier}
}

@misc{supp,
  note = {See Supplemental Material
  for complete proofs of the sample-complexity bounds, the higher-order
  hardness result, and additional numerical details, which includes
  Refs.~\cite{beccaria2007evidence,castellani2005pedestrians,
  cifuentes2026complexity,helstrom1969quantum,hiai1981sufficiency,
  hinsche2025efficient,horn2012matrix,kosterlitz1976spherical,
  mcdiarmid1989bounded,mithardness2026sh,miyao2016quantum,
  openai2026eth,smale2006online}.}
}

@article{furukawa2006systematic,
  title={Systematic derivation of order parameters through reduced density matrices},
  author={Furukawa, Shunsuke and Misguich, Gr{\'e}goire and Oshikawa, Masaki},
  journal={Physical review letters},
  volume={96},
  number={4},
  pages={047211},
  year={2006},
  publisher={APS},
  url={https://journals.aps.org/prl/abstract/10.1103/PhysRevLett.96.047211}
}

\end{document}


\title{Supplemental Material:\\
Provably efficient learning of dominant fluctuations in quantum many-body states}

\author{Nisarga Paul}
\affiliation{Department of Physics and Institute for Quantum Information and Matter,
California Institute of Technology, Pasadena, California 91125, USA}

\maketitle
\onecolumngrid
\tableofcontents

\section{Dominant fluctuation learning}

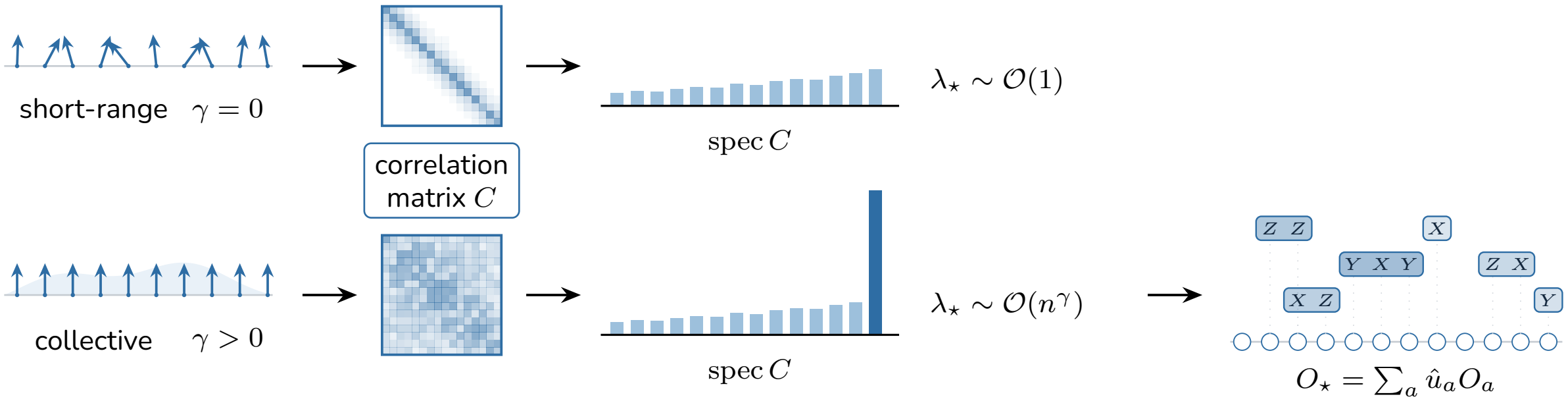
\begin{figure}[t]
\centering
{\renewcommand{\sfdefault}{Nunito-TLF}\sffamily
\begin{tikzpicture}[
  x=1cm,y=1cm,font=\footnotesize,
  ar/.style={-{Stealth[length=2mm,width=1.6mm]},draw=black,line width=0.7pt},
  spin/.style={-{Stealth[length=1.4mm,width=1.2mm]},draw=dfsteel,line width=0.7pt},
  tag/.style={font=\scriptsize,text=black}
]

\draw[dfgrey!70,line width=0.5pt] (0.35,3.45) -- (3.05,3.45);
\foreach \i/\th in {1/88,2/62,3/106,4/72,5/128,6/96,7/54,8/114,9/82,10/100}{
  \fill[dfsteel] ({0.48+0.28*(\i-1)},3.45) circle (0.6pt);
  \draw[spin] ({0.48+0.28*(\i-1)},3.45) -- ++(\th:0.32);}
\node[text=black] at (1.25,3.00) {short-range};
\node[text=black] at (2.60,3.00) {$\gamma=0$};

\fill[dfpale] plot[smooth,variable=\tx,domain=0.35:3.05,samples=70]
  (\tx,{1.15+0.30*sin(180*(\tx-0.35)/2.70)*(1+0.34*sin(560*(\tx-0.35)/2.70+35))})
  -- (3.05,1.15) -- (0.35,1.15) -- cycle;
\draw[dfgrey!70,line width=0.5pt] (0.35,1.15) -- (3.05,1.15);
\foreach \i in {1,...,10}{
  \fill[dfsteel] ({0.48+0.28*(\i-1)},1.15) circle (0.6pt);
  \draw[spin] ({0.48+0.28*(\i-1)},1.15) -- ++(90:0.32);}
\node[text=black] at (1.25,0.70) {collective};
\node[text=black] at (2.60,0.70) {$\gamma>0$};

\draw[ar] (3.35,3.45) -- (3.90,3.45);
\draw[ar] (3.35,1.15) -- (3.90,1.15);

\begin{scope}
  \clip (4.15,2.85) rectangle ++(1.20,1.20);
  \fill[white] (4.15,2.85) rectangle ++(1.20,1.20);
  \foreach \i/\j/\op in {1/1/0.64, 1/2/0.30, 1/3/0.17, 1/4/0.05, 2/1/0.30, 2/2/0.66, 2/3/0.39, 2/4/0.14, 2/5/0.06,
                   3/1/0.17, 3/2/0.39, 3/3/0.66, 3/4/0.28, 3/5/0.14, 3/6/0.05, 4/1/0.05, 4/2/0.14, 4/3/0.28,
                   4/4/0.61, 4/5/0.37, 4/6/0.11, 4/7/0.07, 5/2/0.06, 5/3/0.14, 5/4/0.37, 5/5/0.66, 5/6/0.23,
                   5/7/0.08, 5/8/0.05, 5/9/0.04, 6/3/0.05, 6/4/0.11, 6/5/0.23, 6/6/0.66, 6/7/0.27, 6/8/0.09,
                   6/9/0.06, 7/4/0.07, 7/5/0.08, 7/6/0.27, 7/7/0.66, 7/8/0.24, 7/9/0.16, 7/10/0.04, 8/5/0.05,
                   8/6/0.09, 8/7/0.24, 8/8/0.53, 8/9/0.35, 8/10/0.10, 8/11/0.04, 9/5/0.04, 9/6/0.06, 9/7/0.16,
                   9/8/0.35, 9/9/0.60, 9/10/0.27, 9/11/0.17, 9/12/0.05, 10/7/0.04, 10/8/0.10, 10/9/0.27, 10/10/0.66,
                   10/11/0.36, 10/12/0.10, 10/13/0.04, 11/8/0.04, 11/9/0.17, 11/10/0.36, 11/11/0.66, 11/12/0.37, 11/13/0.13,
                   11/14/0.05, 12/9/0.05, 12/10/0.10, 12/11/0.37, 12/12/0.66, 12/13/0.22, 12/14/0.14, 12/15/0.04, 13/10/0.04,
                   13/11/0.13, 13/12/0.22, 13/13/0.66, 13/14/0.23, 13/15/0.09, 13/16/0.06, 14/11/0.05, 14/12/0.14, 14/13/0.23,
                   14/14/0.43, 14/15/0.22, 14/16/0.13, 15/12/0.04, 15/13/0.09, 15/14/0.22, 15/15/0.66, 15/16/0.31, 16/13/0.06,
                   16/14/0.13, 16/15/0.31, 16/16/0.55}{
    \fill[dfsteel,opacity=\op] ({4.15+0.075*(\i-1)},{4.05-0.075*(\j-1)})
                               rectangle ++(0.075,-0.075);}
\end{scope}
\draw[dfsteel,line width=0.7pt] (4.15,2.85) rectangle ++(1.20,1.20);

\begin{scope}
  \clip (4.15,0.55) rectangle ++(1.20,1.20);
  \fill[white] (4.15,0.55) rectangle ++(1.20,1.20);
  \foreach \i/\j/\op in {1/1/0.56, 1/2/0.29, 1/3/0.18, 1/4/0.26, 1/5/0.30, 1/6/0.15, 1/7/0.17, 1/8/0.21, 1/9/0.25,
                   1/10/0.13, 1/11/0.17, 1/12/0.28, 1/13/0.29, 1/14/0.21, 1/15/0.21, 1/16/0.19, 2/1/0.29, 2/2/0.30,
                   2/3/0.21, 2/4/0.18, 2/5/0.50, 2/6/0.38, 2/7/0.43, 2/8/0.13, 2/9/0.28, 2/10/0.22, 2/11/0.27,
                   2/12/0.16, 2/13/0.30, 2/14/0.10, 2/15/0.19, 2/16/0.22, 3/1/0.18, 3/2/0.21, 3/3/0.56, 3/4/0.55,
                   3/5/0.47, 3/6/0.46, 3/7/0.46, 3/8/0.24, 3/9/0.32, 3/10/0.35, 3/11/0.32, 3/12/0.20, 3/13/0.27,
                   3/14/0.27, 3/15/0.20, 3/16/0.21, 4/1/0.26, 4/2/0.18, 4/3/0.55, 4/4/0.43, 4/5/0.47, 4/6/0.43,
                   4/7/0.19, 4/8/0.36, 4/9/0.44, 4/10/0.37, 4/11/0.31, 4/12/0.20, 4/13/0.27, 4/14/0.22, 4/15/0.18,
                   4/16/0.26, 5/1/0.30, 5/2/0.50, 5/3/0.47, 5/4/0.47, 5/5/0.27, 5/6/0.55, 5/7/0.19, 5/8/0.39,
                   5/9/0.31, 5/10/0.20, 5/11/0.32, 5/12/0.24, 5/13/0.26, 5/14/0.32, 5/15/0.15, 5/16/0.09, 6/1/0.15,
                   6/2/0.38, 6/3/0.46, 6/4/0.43, 6/5/0.55, 6/6/0.38, 6/7/0.52, 6/8/0.26, 6/9/0.22, 6/10/0.45,
                   6/11/0.34, 6/12/0.25, 6/13/0.35, 6/14/0.19, 6/15/0.26, 6/16/0.14, 7/1/0.17, 7/2/0.43, 7/3/0.46,
                   7/4/0.19, 7/5/0.19, 7/6/0.52, 7/7/0.45, 7/8/0.56, 7/9/0.56, 7/10/0.49, 7/11/0.27, 7/12/0.31,
                   7/13/0.21, 7/14/0.15, 7/15/0.23, 7/16/0.30, 8/1/0.21, 8/2/0.13, 8/3/0.24, 8/4/0.36, 8/5/0.39,
                   8/6/0.26, 8/7/0.56, 8/8/0.56, 8/9/0.53, 8/10/0.56, 8/11/0.26, 8/12/0.20, 8/13/0.27, 8/14/0.20,
                   8/15/0.17, 8/16/0.21, 9/1/0.25, 9/2/0.28, 9/3/0.32, 9/4/0.44, 9/5/0.31, 9/6/0.22, 9/7/0.56,
                   9/8/0.53, 9/9/0.56, 9/10/0.43, 9/11/0.31, 9/12/0.48, 9/13/0.48, 9/14/0.27, 9/15/0.14, 9/16/0.12,
                   10/1/0.13, 10/2/0.22, 10/3/0.35, 10/4/0.37, 10/5/0.20, 10/6/0.45, 10/7/0.49, 10/8/0.56, 10/9/0.43,
                   10/10/0.56, 10/11/0.21, 10/12/0.48, 10/13/0.37, 10/14/0.25, 10/15/0.38, 10/16/0.12, 11/1/0.17, 11/2/0.27,
                   11/3/0.32, 11/4/0.31, 11/5/0.32, 11/6/0.34, 11/7/0.27, 11/8/0.26, 11/9/0.31, 11/10/0.21, 11/11/0.29,
                   11/12/0.41, 11/13/0.18, 11/14/0.47, 11/15/0.22, 11/16/0.17, 12/1/0.28, 12/2/0.16, 12/3/0.20, 12/4/0.20,
                   12/5/0.24, 12/6/0.25, 12/7/0.31, 12/8/0.20, 12/9/0.48, 12/10/0.48, 12/11/0.41, 12/12/0.25, 12/13/0.50,
                   12/14/0.36, 12/15/0.40, 12/16/0.37, 13/1/0.29, 13/2/0.30, 13/3/0.27, 13/4/0.27, 13/5/0.26, 13/6/0.35,
                   13/7/0.21, 13/8/0.27, 13/9/0.48, 13/10/0.37, 13/11/0.18, 13/12/0.50, 13/13/0.56, 13/14/0.56, 13/15/0.46,
                   13/16/0.23, 14/1/0.21, 14/2/0.10, 14/3/0.27, 14/4/0.22, 14/5/0.32, 14/6/0.19, 14/7/0.15, 14/8/0.20,
                   14/9/0.27, 14/10/0.25, 14/11/0.47, 14/12/0.36, 14/13/0.56, 14/14/0.48, 14/15/0.28, 14/16/0.18, 15/1/0.21,
                   15/2/0.19, 15/3/0.20, 15/4/0.18, 15/5/0.15, 15/6/0.26, 15/7/0.23, 15/8/0.17, 15/9/0.14, 15/10/0.38,
                   15/11/0.22, 15/12/0.40, 15/13/0.46, 15/14/0.28, 15/15/0.48, 15/16/0.54, 16/1/0.19, 16/2/0.22, 16/3/0.21,
                   16/4/0.26, 16/5/0.09, 16/6/0.14, 16/7/0.30, 16/8/0.21, 16/9/0.12, 16/10/0.12, 16/11/0.17, 16/12/0.37,
                   16/13/0.23, 16/14/0.18, 16/15/0.54, 16/16/0.32}{
    \fill[dfsteel,opacity=\op] ({4.15+0.075*(\i-1)},{1.75-0.075*(\j-1)})
                               rectangle ++(0.075,-0.075);}
\end{scope}
\draw[dfsteel,line width=0.7pt] (4.15,0.55) rectangle ++(1.20,1.20);

\node[text=black,align=center,draw=dfsteel,line width=0.5pt,
      rounded corners=2pt,inner sep=3pt,fill=white] at (4.75,2.30)
      {correlation\\ matrix $C$};

\draw[ar] (5.60,3.45) -- (6.15,3.45);
\draw[ar] (5.60,1.15) -- (6.15,1.15);

\foreach \i/\h in {1/0.13,2/0.15,3/0.14,4/0.17,5/0.19,6/0.18,7/0.22,
                   8/0.21,9/0.25,10/0.27,11/0.26,12/0.30,13/0.33,14/0.37}{
  \fill[dfsky] ({6.45+0.20*(\i-1)},3.05) rectangle ++(0.13,\h);}
\draw[black,line width=0.6pt] (6.35,3.05) -- (9.35,3.05);
\node[text=black] at (7.85,2.68) {$\mathrm{spec}\,C$};
\node[anchor=west,text=black] at (9.55,3.30) {$\lambda_\star\sim \O(1)$};

\foreach \i/\h in {1/0.13,2/0.15,3/0.14,4/0.17,5/0.19,6/0.18,7/0.22,
                   8/0.21,9/0.25,10/0.27,11/0.26,12/0.30,13/0.33}{
  \fill[dfsky] ({6.45+0.20*(\i-1)},0.75) rectangle ++(0.13,\h);}
\fill[dfsteel] (9.05,0.75) rectangle ++(0.13,1.45);
\draw[black,line width=0.6pt] (6.35,0.75) -- (9.35,0.75);
\node[text=black] at (7.85,0.38) {$\mathrm{spec}\,C$};
\node[anchor=west,text=black] at (9.55,1.05) {$\lambda_\star\sim \O(n^{\gamma})$};

\draw[ar] (11.85,1.15) -- (12.40,1.15);

\draw[dfgrey!70,line width=0.5pt] (12.68,0.68) -- (16.02,0.68);
\foreach \i in {1,...,12}{
  \node[circle,draw=dfsteel,line width=0.35pt,fill=white,minimum size=1.7mm,
        inner sep=0pt] at ({12.80+0.28*(\i-1)},0.68) {};}

\foreach \xs/\yt in {13.08/1.70, 13.36/1.70, 14.76/1.70,
                     13.92/1.34, 14.20/1.34, 14.48/1.34, 15.32/1.34, 15.60/1.34,
                     13.36/0.98, 13.64/0.98, 15.88/0.98}{
  \draw[dfgrey!60,line width=0.3pt,dotted] (\xs,0.76) -- (\xs,\yt);}

\foreach \xa/\xb/\yb/\op in {12.94/13.50/1.70/0.38, 14.62/14.90/1.70/0.18,
                             13.78/14.62/1.34/0.44, 15.18/15.74/1.34/0.26,
                             13.22/13.78/0.98/0.32, 15.74/16.02/0.98/0.20}{
  \fill[dfsteel,opacity=\op,rounded corners=1.5pt] (\xa,\yb) rectangle ++({\xb-\xa},0.24);
  \draw[dfsteel,line width=0.45pt,rounded corners=1.5pt] (\xa,\yb) rectangle ++({\xb-\xa},0.24);}

\foreach \xs/\ys/\P in {13.08/1.82/Z, 13.36/1.82/Z, 14.76/1.82/X,
                        13.92/1.46/Y, 14.20/1.46/X, 14.48/1.46/Y,
                        15.32/1.46/Z, 15.60/1.46/X,
                        13.36/1.10/X, 13.64/1.10/Z, 15.88/1.10/Y}{
  \node[font=\tiny,text=dfink] at (\xs,\ys) {$\P$};}

\node[text=black] at (14.35,0.28) {$O_\star=\sum_a\hat u_aO_a$};

\end{tikzpicture}%
}
\caption{\textbf{Dominant fluctuations.} Short-range correlations give a bounded dominant variance $\lambda_\star=\O(1)$, whereas extensive correlations can yield $\lambda_\star\sim n^\gamma$ ($\gamma>0$). The correlation matrix $C$ determines $\lambda_\star$ and the dominant fluctuation $O_\star$.}
\label{fig:S1dominant}
\end{figure}

\subsection{Setup and main results}

\noindent Let $\rho$ be a quantum state on $n$ qubits. We take this to implicitly define a family of states $\{\rho^{(n)}\}_{n\in S}$ with a sequence of system sizes $S\subset \mathbb{Z}$. Local operators act on the corresponding Hilbert space for each system size. Asymptotic notation is with respect to large $n$. For any observable $O$, we define
\begin{equation}
    \langle O\rangle \coloneqq \Tr(\rho O) ,\qquad \mathrm{Var}(O) \coloneqq \langle O^2\rangle-\langle O\rangle^2.
\end{equation}
We distinguish \textit{quantum access} and \textit{classical access} models, also referred to as quantum and classical settings. In the quantum setting, we assume we can measure any $\langle O\rangle$, where $O$ has $\O(1)$ support, in $\O(1)$ time. In the classical setting, we assume we have access to a succinct classical description of the state (such as a neural quantum state or tensor network) which allows us to evaluate $\langle O\rangle$ under the same conditions. Due to the similarity of assumptions, we will not carefully distinguish the quantum and classical access models going forward. In particular, we will not need to make assumptions about access to wavefunction amplitudes, for which the classical and quantum settings would sharply differ. \par 

Let $\mathcal{P}=\{O_1,\ldots, O_m\}$ be a set of distinct non-identity Pauli operators, which we refer to as the \textit{probe set} (with $O_i\in \mathcal{P}$ a \textit{probe}). We will require each $O\in \mathcal{P}$ to be geometrically $k$-local, $k=\O(1)$. Hence $m\coloneqq|\mathcal{P}|=\O(n)$. Define the $m\times m$ correlation matrix~\cite{qi2019determining}
\begin{equation}
\label{eq:correlationmatrix}
    C_{ab} = \frac12 \langle O_a O_b + O_bO_a\rangle -\langle O_a\rangle\langle O_b\rangle. 
\end{equation}
For any $\vec u\in \mathbb{R}^m$, we have $\vec u^\top C\vec u = \var{O_{\vec u}}$ where $O_{\vec u} = \sum_{a=1}^m u_a O_a$. Thus $C$ is positive semidefinite. Moreover, $C$ is real, symmetric, and has diagonals $|C_{aa}| = |1-\langle O_a\rangle^2| \leq 1$. It follows that the spectrum of $C$ lies in $\mathbb{R}_{\geq 0}$. Let $\lambda_\star(C)$ denote its largest eigenvalue. We have $ \lambda_{\star}(C) \leq \Tr C \leq m = \O(n)$. \par

\begin{definition}[Dominant fluctuation] The \textit{dominant variance} of a state $\rho$ in a probe set $\mathcal{P}$ is the largest eigenvalue of Eq.~\eqref{eq:correlationmatrix}, $\lambda_\star(C)$. The \textit{dominant fluctuations} are the observables $O_{\vec u}=\sum_a u_aO_a$ whose normalized coefficient vectors belong to the top eigenspace of $C$. 
\end{definition}
\par 
We pose the following learning task for the dominant variance. Assume there exists an $n_0$ and fix constants $b,c,\eta>0,0<\gamma\leq 1$ such that for all $n>n_0$, exactly one of the following is true:
\begin{equation}\label{eq:detection}
    \mathrm{Hypothesis\,\,1}: \lambda_{\star}(C) \leq b,\qquad \mathrm{Hypothesis\,\,2}: \lambda_{\star}(C) \geq cn^\gamma.
\end{equation}
We seek an algorithm which chooses the correct hypothesis with a probability at least $1-\eta$. For $k$-local probes, it suffices to choose $n_0$ such that $n_0^\gamma  \geq (3^k\cdot 2b e)/c$. Our main result for this learning task is the following.

\begin{theorem}[Detection]
For sufficiently large $n$, there is a randomized algorithm using only single-site measurements that distinguishes the hypotheses in Eq.~\eqref{eq:detection} with probability at least $1-\eta$ using 
\begin{equation}\label{eq:detectionscaling}
    \O\left(n^{1-\gamma}\left[1+\log \frac{1}{\eta}\right]\right)
\end{equation}
copies of $\rho$. Conversely, any algorithm which succeeds with probability at least $2/3$ requires $\Omega(n^{1-\gamma})$ copies of $\rho$. For $\gamma=1$, this lower bound assumes $c\leq1$.
\label{thm:detection}
\end{theorem}
\noindent The lower bound holds even if arbitrary collective measurements are allowed. Hence the sample complexity is $\Theta(n^{1-\gamma})$ at constant $\eta$. In the classical setting, the number of observable evaluations needed is $\O(n\cdot n^{1-\gamma})$ since $n$ single-site measurements are needed per copy. We prove Thm.~\ref{thm:detection} in Sec.~\ref{sec:detection}.\par 

We also pose a learning task, which we dub \textit{discovery}, for an operator whose variance in $\rho$ is close to maximal. In particular, for $0<\delta\ll 1$, we seek an algorithm returning a unit vector $\hat{\vec u}\in \mathbb{R}^m$ satisfying 
\begin{equation}
    \hat{\vec u}^\top C\hat{\vec u} \geq (1-\delta)\,\lambda_{\star}(C).
\end{equation}
If $\lambda_{\star}(C)$ has a (nearly) degenerate eigenspace, then we ask for any unit vector lying (approximately) inside. For this task, we need to use spatial locality more explicitly. Let $\mathfrak{d}$ be a constant such that each $O\in \mathcal{P}$ has support overlapping the supports of at most $\mathfrak{d}$ operators in $\mathcal{P}$, including itself. By locality, $\mathfrak{d}=\O(1)$. Generally, $\mathfrak{d}$ depends on $k$ and the coordination number of the lattice. Our main result for this learning task is the following.\par 

\begin{theorem}[Discovery]
Assume $\mathfrak{d}=\O(1)$ and fix $0<\gamma\leq 1, c>0$, and $0<\delta \leq 1/4$. Suppose $\lambda_{\star}(C) \geq cn^\gamma.$ For all sufficiently large $n$, there is a randomized algorithm that outputs $\hat{\vec u}\in \mathbb{R}^m$ satisfying $\hat{\vec u}^\top C\hat{\vec u} \geq (1-\delta)\,\lambda_{\star}(C)$ with probability at least $1-\eta$, using 
\begin{equation}
    \O\left(\frac{n^{1-\gamma}}{\delta^2}\log\frac{n}{\eta}\right)
\end{equation}
copies of $\rho$. Conversely, in the worst case over all $\mathcal{P}$, for $0<\delta \leq 1/64$, any protocol that satisfies $\hat{\vec u}^\top C\hat{\vec u} \geq (1-\delta)\,\lambda_{\star}(C)$ with probability at least $2/3$ for all states with $ \lambda_{\star}(C) =\Theta(cn^\gamma)$ requires $\Omega(n^{1-\gamma}/\delta^2)$ copies of $\rho$. 
\label{thm:discovery}
\end{theorem}
\noindent The algorithm uses only single-site measurements of $\rho$, while the lower bound holds even if arbitrary collective measurements are allowed. Hence the sample complexity is $\Theta(n^{1-\gamma})$ up to logarithmic factors, at constant $\delta,\eta$. We will prove Theorem~\ref{thm:discovery} in Sec.~\ref{sec:discovery}. 
\par 

For the largest fluctuations ($\gamma=1$), we improve the sample complexity to $\O(\delta^{-2})$, an improvement by a factor of $\log n$ and more tightly matching the lower bound. We establish this stronger result in
Corollary~\ref{cor:constantcopy}.
\begin{corollary}[Improved discovery]
\label{cor:constantcopy}
Suppose $\lambda_\star(C)\geq cn$ for some constant $c>0$. Then, for sufficiently large $n$, the algorithm
of Thm.~\ref{thm:discovery} needs only $\O\left(\frac{\log(1/\eta)}{\delta^2}\right)$ copies of $\rho$, independent of $n$.
\end{corollary}

\par 
\noindent \textit{Matrix concentration tools.} We review standard matrix Chernoff and Bernstein inequalities which are useful later. We use $A\preceq B$ to denote that $B-A$ is positive semidefinite.  
\begin{lemma}[Matrix concentration]
Let $ X_1,\ldots,  X_t$ be independent positive-semidefinite $d\times d$ random matrices with $0\preceq  X_r \preceq RI$, where $R>0$, and set $\mu_{\mathrm{max}}=\lambda_{\star}\left(\sum_r \mathbb{E}[ X_r]\right)$. \par 
\begin{enumerate}
    \item Then for every $\theta \geq e$ we have $\mathbb{P}\left[\lambda_{\star}\left(\sum_r  X_r\right)\geq \theta \mu_{\mathrm{max}}\right] \leq d \left(\frac{e}{\theta}\right)^{\theta\mu_{\mathrm{max}}/R}.$
\item If $x_1,\ldots, x_t$ are independent scalar random variables with $0\leq x_r\leq R$ and $\mu = \sum_r \mathbb{E}[x_r]$ then $\mathbb{P}\left[\sum_r x_r \leq \frac12\mu\right]\leq \exp(-\frac{\mu}{8R})$. 
\item Let $ X_1,\ldots,  X_t$ be independent self-adjoint $d\times d$ random matrices with mean zero and $\|X_r\|\leq R$ almost surely for every $r$. Define
\begin{equation}
    \sigma^2 = \left\|\sum_r \mathbb{E}[ X_r^2]\right\|.
\end{equation}
Then for each $\theta \geq 0$, we have
\begin{equation}    \mathbb{P}\left[\lambda_{\star}\left(\sum_r  X_r\right)\geq \theta \right] \leq d \exp\left( -\frac{\theta^2/2}{\sigma^2+R\theta/3}\right).
\end{equation}
Using the fact that the minimum eigenvalue of $ X_r$ is $-\lambda_{\star}(- X_r)$ and applying a union bound, we also have that $\mathbb{P}\left[\left\|\sum_r  X_r\right\|\geq \theta \right] \leq 2d\exp\left( -\frac{\theta^2/2}{\sigma^2+R\theta/3}\right)$. 
\end{enumerate}
\label{lem:concentrationtools}
\end{lemma}
\begin{proof}
    For the proofs of these statements, we refer to Corollary 5.2, Remark 5.3, and Theorem 6.1 of Ref.~\cite{tropp2012user}.
\end{proof}

\subsection{Detection}
\label{sec:detection}
\noindent In this section, we prove Theorem~\ref{thm:detection}. We first outline the learning protocol which distinguishes Hypothesis 1 and Hypothesis 2 with probability at least $1-\eta$ using $\O(n^{1-\gamma}[1+\log(1/\eta)])$ copies of $\rho$, and then establish the $\Omega(n^{1-\gamma})$ lower bound on the sample complexity. \par

\subsubsection{Upper bound}

\noindent We first define a randomized measurement primitive which uses two copies of $\rho$ as follows~\cite{huang2020predicting}. We perform single-site measurements on the $n$ qubits of each copy separately. In each case we choose a random basis vector $\mathsf{B} = (B_1,\ldots, B_n) \in \{X,Y,Z\}^n$, with the $B_i$ chosen independently and uniformly. We measure the qubit $i$ of both copies in the eigenbasis of $B_i$.\par 

Recall our probe set $\mathcal{P}$ of size $m$ consists of geometrically $k$-local Paulis and defines the $m\times m$ correlation matrix $C$ in Eq.~\eqref{eq:correlationmatrix}. For any $\mathsf{B} $, there are probes $O_a\in \mathcal{P}$ compatible with $\mathsf{B}$ in the following sense. We expand $O_a = \prod_{i=1}^nO_{a,i}$ with $O_{a,i} \in \{I,X,Y,Z\}$ and say $O_a$ is \textit{compatible} with $\mathsf{B}$ if $O_{a,i} \neq I \to  O_{a,i} = B_i$ for each $i$. If $q_a$ is the weight of $O_a$ (i.e. the number of $O_{a,i}\neq I$) then the probability that $O_a$ is compatible with $\mathsf{B}$ is $3^{-q_a}$. \par 

For any $\mathsf B$, define a subset $\mathcal{R}_{\mathsf B}\subset \mathcal{P}$ of \textit{retained} probes as follows. For each $O_a$ compatible with $\mathsf B$, we independently retain $O_a$ with probability $3^{q_a-k}$. Therefore for each $O_a\in\mathcal{P}$ we have $O_a\in \mathcal{R}_{\mathsf B}$ with a probability $p\coloneqq 3^{-q_a}3^{q_a-k} = 3^{-k}$. Next, let $s_a,s_a'\in\{\pm 1\}$ be the measurement outcome of $O_a$ in the two copies of $\rho$ and define $\vec y\in\mathbb{R}^m$ by
\begin{equation}
\label{eq:randomyvector}
  y_a =   \begin{cases}
       \frac{s_a-s_a'}{\sqrt{2}}, & O_a\in\mathcal{R}_{\mathsf B}\\
       0, & O_a\not\in \mathcal{R}_{\mathsf B}.
    \end{cases}
\end{equation}
The idea behind $\vec y$ is as follows. If all the probes could be measured simultaneously, then the vector $\vec d=(\vec s-\vec s')/\sqrt{2}$ would satisfy $\mathbb{E}[\vec d\vec d^\top] = C$. However, not all probes can be measured simultaneously because they do not all commute. Only a random subset of the probes is compatible with $\mathsf B$, so $\mathbb{E}[\vec y\vec y^\top]$ is not exactly equal to $C$, but to a randomly masked version of $C$ whose $(a,b)$ entry is nonzero only when $O_a,O_b \in \mathcal{R}_{\mathsf B}$. We will show that this randomly masked version of $C$ can still be used for the detection task. Let us define
\begin{equation}\label{eq:defSigma}
    \Sigma \coloneqq \mathbb{E}[\vec y\vec y^\top].
\end{equation}
The following lemma helps to characterize $\Sigma$.

\definecolor{dfink}{HTML}{10243A}
\definecolor{dfsteel}{HTML}{2E6DA4}
\definecolor{dfsky}{HTML}{9DC0DC}
\definecolor{dfpale}{HTML}{E9F1F8}
\definecolor{dfgrey}{HTML}{AEB6BF}

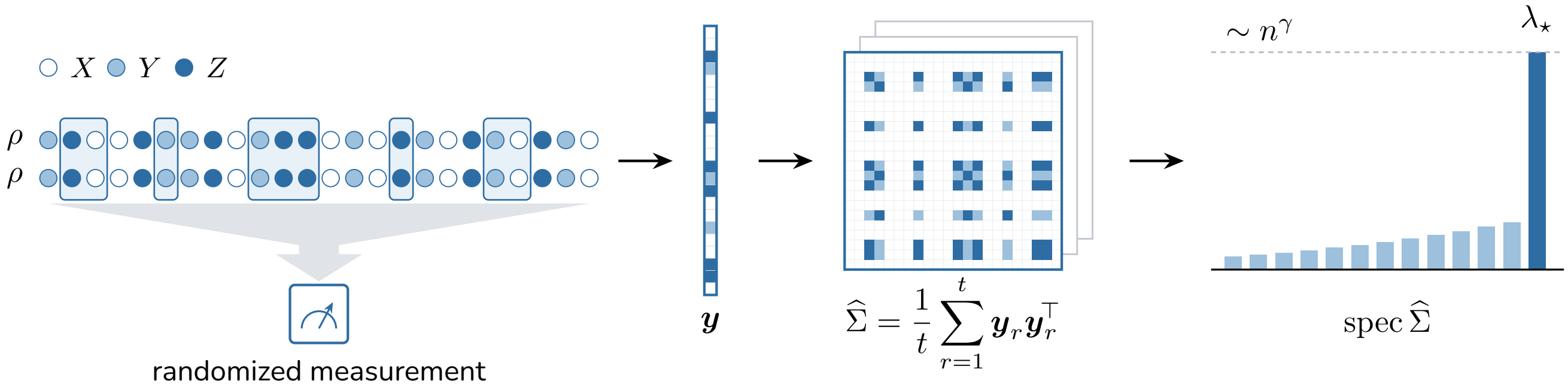
\begin{figure}[t]
\centering
{\renewcommand{\sfdefault}{Nunito-TLF}\sffamily
\begin{tikzpicture}[
  x=1cm,y=1cm,font=\footnotesize,
  ar/.style={-{Stealth[length=2.2mm,width=1.8mm]},draw=black,line width=0.8pt},
  site/.style={circle,draw=dfsteel,line width=0.35pt,minimum size=1.9mm,inner sep=0pt},
  tag/.style={font=\small,text=black},
  mth/.style={font=\normalsize,text=black}
]

\node[site,fill=white]   at (0.55,3.98) {}; \node[tag,anchor=west] at (0.68,3.98) {$X$};
\node[site,fill=dfsky]   at (1.30,3.98) {}; \node[tag,anchor=west] at (1.43,3.98) {$Y$};
\node[site,fill=dfsteel] at (2.05,3.98) {}; \node[tag,anchor=west] at (2.18,3.98) {$Z$};

\foreach \l/\r in {0.68/1.20, 1.72/1.98, 2.76/3.54, 4.32/4.58, 5.36/5.88}{
  \fill[dfpale,rounded corners=1.5pt] (\l,2.52) rectangle (\r,3.42);
  \draw[dfsteel,line width=0.5pt,rounded corners=1.5pt] (\l,2.52) rectangle (\r,3.42);}

\foreach \i/\c in {1/dfsky,2/dfsteel,3/white,4/white,5/dfsteel,6/dfsky,7/dfsky,
                   8/dfsteel,9/white,10/dfsky,11/dfsteel,12/dfsteel,13/white,
                   14/dfsky,15/white,16/dfsteel,17/dfsky,18/white,19/dfsteel,
                   20/dfsky,21/white,22/dfsteel,23/dfsky,24/white}{
  \node[site,fill=\c] at ({0.55+0.26*(\i-1)},3.18) {};
  \node[site,fill=\c] at ({0.55+0.26*(\i-1)},2.76) {};}
\node[mth,anchor=east] at (0.38,3.18) {$\rho$};
\node[mth,anchor=east] at (0.38,2.76) {$\rho$};

\fill[dfgrey!38]
  (0.55,2.48) -- (6.53,2.48) -- (3.76,2.02) -- (3.76,1.92) -- (4.02,1.92)
  -- (3.54,1.62) -- (3.06,1.92) -- (3.32,1.92) -- (3.32,2.02) -- cycle;
\draw[dfsteel,line width=0.8pt,rounded corners=1.5pt,fill=white]
      (3.22,0.94) rectangle ++(0.64,0.64);
\draw[dfsteel,line width=0.6pt] (3.35,1.10) arc (180:0:0.19);
\draw[dfsteel,line width=0.6pt,-{Stealth[length=1.2mm,width=1mm]}]
      (3.54,1.10) -- ++(62:0.33);
\node[tag] at (3.54,0.64) {randomized measurement};

\draw[ar] (6.85,2.95) -- (7.45,2.95);

\fill[white] (7.800,1.470) rectangle (7.935,4.440);
\foreach \a/\c in {3/dfsteel, 4/dfsky, 8/dfsteel, 12/dfsteel, 13/dfsky, 14/dfsteel, 17/dfsky, 20/dfsteel, 21/dfsteel}{
  \fill[\c] (7.800,{4.440-0.135*(\a-1)}) rectangle ++(0.135,-0.135);}
\foreach \a in {1,...,21}{
  \draw[dfgrey!50,line width=0.2pt] (7.800,{4.440-0.135*\a}) -- (7.935,{4.440-0.135*\a});}
\draw[dfsteel,line width=0.8pt] (7.800,1.470) rectangle (7.935,4.440);
\node[mth] at (7.867,1.16) {$\boldsymbol y$};

\draw[ar] (8.40,2.95) -- (9.00,2.95);

\foreach \o in {0.34,0.17}{
  \fill[white] ({9.35+\o},{1.75+\o}) rectangle ++(2.40,2.40);
  \draw[dfgrey!75,line width=0.55pt] ({9.35+\o},{1.75+\o}) rectangle ++(2.40,2.40);}
\fill[white] (9.35,1.75) rectangle ++(2.40,2.40);
\foreach \i in {1,...,21}{
  \draw[dfgrey!25,line width=0.2pt] ({9.350+0.109091*\i},1.75) -- ({9.350+0.109091*\i},4.15);
  \draw[dfgrey!25,line width=0.2pt] (9.350,{1.75+0.109091*\i}) -- (11.75,{1.75+0.109091*\i});}
\foreach \i/\j/\c in {3/3/dfsteel, 3/4/dfsky, 3/8/dfsteel, 3/12/dfsteel, 3/13/dfsky, 3/14/dfsteel,
                   3/17/dfsky, 3/20/dfsteel, 3/21/dfsteel, 4/3/dfsky, 4/4/dfsteel, 4/8/dfsky,
                   4/12/dfsky, 4/13/dfsteel, 4/14/dfsky, 4/17/dfsteel, 4/20/dfsky, 4/21/dfsky,
                   8/3/dfsteel, 8/4/dfsky, 8/8/dfsteel, 8/12/dfsteel, 8/13/dfsky, 8/14/dfsteel,
                   8/17/dfsky, 8/20/dfsteel, 8/21/dfsteel, 12/3/dfsteel, 12/4/dfsky, 12/8/dfsteel,
                   12/12/dfsteel, 12/13/dfsky, 12/14/dfsteel, 12/17/dfsky, 12/20/dfsteel, 12/21/dfsteel,
                   13/3/dfsky, 13/4/dfsteel, 13/8/dfsky, 13/12/dfsky, 13/13/dfsteel, 13/14/dfsky,
                   13/17/dfsteel, 13/20/dfsky, 13/21/dfsky, 14/3/dfsteel, 14/4/dfsky, 14/8/dfsteel,
                   14/12/dfsteel, 14/13/dfsky, 14/14/dfsteel, 14/17/dfsky, 14/20/dfsteel, 14/21/dfsteel,
                   17/3/dfsky, 17/4/dfsteel, 17/8/dfsky, 17/12/dfsky, 17/13/dfsteel, 17/14/dfsky,
                   17/17/dfsteel, 17/20/dfsky, 17/21/dfsky, 20/3/dfsteel, 20/4/dfsky, 20/8/dfsteel,
                   20/12/dfsteel, 20/13/dfsky, 20/14/dfsteel, 20/17/dfsky, 20/20/dfsteel, 20/21/dfsteel,
                   21/3/dfsteel, 21/4/dfsky, 21/8/dfsteel, 21/12/dfsteel, 21/13/dfsky, 21/14/dfsteel,
                   21/17/dfsky, 21/20/dfsteel, 21/21/dfsteel}{
  \fill[\c] ({9.350+0.109091*(\i-1)},{4.15-0.109091*(\j-1)}) rectangle ++(0.109091,-0.109091);}
\draw[dfsteel,line width=0.8pt] (9.35,1.75) rectangle ++(2.40,2.40);
\node[mth] at (10.55,1.16)
  {$\displaystyle\widehat\Sigma=\frac{1}{t}\sum_{r=1}^{t}\boldsymbol y_r\boldsymbol y_r^{\!\top}$};

\draw[ar] (12.50,2.95) -- (13.10,2.95);

\foreach \i/\h in {1/0.14,2/0.16,3/0.18,4/0.21,5/0.24,6/0.27,
                   7/0.30,8/0.34,9/0.38,10/0.42,11/0.47,12/0.52}{
  \fill[dfsky] ({13.55+0.28*(\i-1)},1.75) rectangle ++(0.19,\h);}
\fill[dfsteel] (16.91,1.75) rectangle ++(0.19,2.40);
\draw[black,line width=0.6pt] (13.40,1.75) -- (17.30,1.75);
\draw[dfgrey,line width=0.5pt,dash pattern=on 1.6pt off 1.4pt] (13.40,4.15) -- (17.30,4.15);
\node[mth,anchor=west] at (13.45,4.40) {$\sim n^{\gamma}$};
\node[mth,anchor=south] at (17.00,4.26) {$\lambda_\star$};
\node[mth] at (15.35,1.20) {$\mathrm{spec}\,\widehat\Sigma$};

\end{tikzpicture}
}
\caption{\textbf{Randomized measurement primitive.} Two copies of $\rho$ are measured in the same randomly chosen local Pauli bases, producing a sparse vector $\vec y$ of outcome differences. Averaging gives an estimator $\widehat\Sigma$ for the masked correlation matrix $\Sigma=\mathsf M\circ C$.}
\label{fig:supp_protocol}
\end{figure}

\begin{lemma}[Properties of $\Sigma$] $\vec y$ [Eq.~\eqref{eq:randomyvector}] and $\Sigma$ [Eq.~\eqref{eq:defSigma}] satisfy the following properties, with $p=3^{-k}$, $m=|\mathcal{P}|$, and $C$ defined in Eq.~\eqref{eq:correlationmatrix}: (1) $p^2C\preceq \Sigma \preceq p\lambda_{\star}(C) I$. (2) $\|\vec y\|_2^2 \leq 2m$. 
\label{lem:REP}
\end{lemma}
\begin{proof}
We start by defining vector \begin{equation}
        \mathsf{i}_a = \begin{cases}
        1 & O_a \in \mathcal{R}_{\mathsf{B}}\\
        0 & \mathrm{else}.
\end{cases}
\end{equation}
If $\mathsf{i}_a\mathsf{i}_b=1$, then $O_a$ and $O_b$ are both compatible with the basis $\mathsf B$, and hence they commute and the product of their measurement outcomes is the measurement outcome of $O_aO_b$. Independence of the two copies of $\rho$ implies
\begin{equation}
    \begin{aligned}
        \mathbb{E}[y_ay_b \mid \mathsf{i}_a\mathsf{i}_b=1] &= \frac12 \mathbb{E}[(s_a-s_a')(s_b-s_b')]\\
        &= \mathbb{E}[s_as_b]-\mathbb{E}[s_a]\mathbb{E}[s_b]\\
        &= \Tr(\rho O_aO_b)-\Tr(\rho O_a)\Tr(\rho O_b)\\
        &= C_{ab}.
    \end{aligned}
\end{equation}
Consequently, 
\begin{equation}\label{eq:sigmamaskC}
\begin{aligned}
    \Sigma &= \mathsf{M}\circ C,
\end{aligned}
\end{equation}
where $\circ$ denotes entrywise (i.e. Hadamard) product and we refer to $\mathsf{M}_{ab} =\mathbb{E}[\mathsf{i}_a\mathsf{i}_b]$ as a \textit{mask}. Note that $\mathbb{E}[\mathsf{i}_a\mathsf{i}_b]-\mathbb{E}[\mathsf{i}_a]\mathbb{E}[\mathsf{i}_b]$ is manifestly a covariance matrix, and $\mathbb{E}[\mathsf{i}_a]=p$ for every $a$. Hence $\mathsf{M}-p^2J\succeq 0$, where $J$ is the matrix with each entry equal to $1$. The Schur product theorem~\cite{horn2012matrix} implies that the entrywise product of two positive semidefinite matrices is positive semidefinite. Since $C\succeq 0$, we have
\begin{equation}
    \mathsf{M}\circ C -p^2 C = (\mathsf{M}-p^2J)\circ C \succeq 0.
\end{equation}
This proves the lower bound in (1), $p^2 C\preceq \Sigma$. For the upper bound, note that $\mathsf{M}/p$ is positive semidefinite and has a unit diagonal, since $\mathsf{M}_{aa} = \mathbb{E}[\mathsf{i}_a] = p$. Since $C\preceq \lambda_{\star}(C) I$, we have $ (\mathsf{M}/p)\circ (\lambda_{\star}(C)I - C)\succeq 0$ by the Schur product theorem. Thus $ (\mathsf{M}/p) \circ C \preceq \lambda_{\star}(C) \,  (\mathsf{M}/p) \circ I) = \lambda_{\star}(C) I.$ Multiplying by $p$ produces $\Sigma\preceq p \lambda_{\star}(C) I$, which proves the upper bound of (1). Finally, the proof of (2) is straightforward: noting that $\vec y \in \mathbb{R}^m$ has each entry belonging to $\{0,\pm \sqrt{2}\}$, we immediately have $\|\vec y\|_2^2 \leq 2m$. 
\end{proof}
\noindent A single randomized measurement protocol (single-site measurements on two copies of $\rho$) produces a vector $\vec y$. Our learning algorithm is as follows. We produce $t$ such vectors $\{\vec y_r\}_{r=1}^t$, using $2t$ physical copies, and compute an estimator for $\Sigma$:
\begin{equation}
    \widehat \Sigma = \frac1t \sum_{r=1}^t \vec y_r\vec y_r^\top. 
\end{equation}
Recall that we assume that exactly one of the following hypotheses is true: either $\lambda_{\star}(C) \leq b$ (Hypothesis 1) or $\lambda_{\star}(C) \geq cn^\gamma$ (Hypothesis 2). Moreover, by Lemma~\ref{lem:REP} we have that $p^2C\preceq \Sigma \preceq p\lambda_{\star}(C)I$ and hence $p^2\lambda_{\star}(C) \leq \lambda_{\star}(\Sigma) \leq p \lambda_{\star}(C)$ (with $p=3^{-k}$). Therefore, in terms of $\Sigma$, we have either $\lambda_{\star}(\Sigma) \leq pb$ (Hypothesis 1) or $ \lambda_{\star}(\Sigma) \geq p^2 cn^\gamma$ (Hypothesis 2), where $n$ is assumed large enough that these are distinct. Knowing $\Sigma$ would allow us to distinguish Hypotheses 1 and 2; however, we have access only to the noisy estimator $\widehat \Sigma$, so we adopt the protocol of choosing 
\begin{equation}
\label{eq:detectionprotocol}
  \mathrm{H}= \begin{cases}
        \mathrm{Hypothesis\,\,2} & \mathrm{if}\,\,\,\lambda_{\star}(\widehat\Sigma) \geq \frac12 p^2 cn^\gamma \\
        \mathrm{Hypothesis\,\,1} & \mathrm{otherwise}
    \end{cases}.
\end{equation}
Requiring Eq.~\eqref{eq:detectionprotocol} to succeed with probability at least $1-\eta$ produces a sufficient lower bound on $t$. We now bound the failure probability, which is a sum of $\mathbb{P}[\mathrm{H}=1 \mid 2]$ and $\mathbb{P}[\mathrm{H}=2 \mid 1]$.  

\par 

$\mathbb{P}[\mathrm{H}=2 \mid 1]$, the probability that we choose Hypothesis 2 when Hypothesis 1 is correct, measures the likelihood of a large upward fluctuation in $\lambda_{\star}(\widehat\Sigma)$. In the notation of Lemma~\ref{lem:concentrationtools}(1), set $X_r = \vec y_r\vec y_r^\top$, note that $0\preceq X_r\preceq 2mI$ by Lemma~\ref{lem:REP}, and that $\lambda_{\star}(\sum_{r=1}^t\mathbb{E}[X_r]) = t\lambda_{\star}(\Sigma) \leq tpb$ under Hypothesis 1. Then 
\begin{equation}
    \mathbb{P}[\mathrm{H}=2\mid 1] = \mathbb{P}\left[\lambda_{\star}\left(\sum_{r=1}^tX_r\right) \geq \frac12 tp^2cn^\gamma\right]\leq m \left(\frac{2eb}{pcn^\gamma}\right)^{tp^2cn^\gamma/4m}.
\end{equation}
Taking a logarithm, we find in terms of some positive constants $a_1$ and $a_2$ (using $m=\O(n)$) that 
\begin{equation}
    \log \mathbb{P}[\mathrm{H}=2\mid 1] \leq a_1\log n - a_2 tn^{\gamma-1} \log n.
\end{equation}
Hence with $t= \Omega(n^{1-\gamma})$, we can make the right hand side arbitrarily negative (hence $\mathbb{P}[\mathrm{H}=2\mid 1]$ polynomially small) at large $n$. To ensure $\mathbb{P}[\mathrm{H}=2\mid 1] \leq \eta/2$, it suffices to take
\begin{equation}\label{eq:tupper1}
t \geq a_3 n^{1-\gamma} \left(1+\frac{\log(1/\eta)}{\log n}\right)
\end{equation}
at sufficiently large $n$, for some constant $a_3>0$. \par 

$\mathbb{P}[\mathrm{H}=1\mid 2]$, the probability that we choose Hypothesis 1 when Hypothesis 2 is correct, measures the likelihood of a large downward fluctuation of $\lambda_{\star}(\widehat \Sigma)$. Supposing Hypothesis 2 holds, let $\hat{\vec u}$ be a unit top eigenvector of $C$. Defining the scalar variables $x_r = (\hat{\vec u}\cdot \vec y_r)^2$, Lemma~\ref{lem:REP} and Hypothesis 2 imply $\mathbb{E}[x_r] = \hat{\vec u}^\top \Sigma \hat{\vec u} \geq p^2  \hat{\vec u}^\top C \hat{\vec u} \geq p^2 cn^\gamma$ and $0\leq x_r \leq 2m$. If we incorrectly accept Hypothesis 1, then 
\begin{equation}
    \frac1t \sum_{r=1}^t x_r =  \hat{\vec u}^\top \widehat\Sigma \hat{\vec u} \leq \lambda_{\star}(\widehat\Sigma) < \frac12 p^2 cn^\gamma,
\end{equation}
i.e. the empirical average of the $x_r$ is smaller than half its expected value. Then Lemma~\ref{lem:concentrationtools}(2) gives 
\begin{equation}
    \mathbb{P}[\mathrm{H}=1\mid 2] \leq \exp(-\frac{tp^2cn^\gamma}{16m}).
\end{equation}
In order for the right hand side to be $\leq \eta/2$, it suffices to take 
\begin{equation}
    t\geq a_4 n^{1-\gamma}\log \frac{2}{\eta},
\end{equation}
for a constant $a_4>0$. Combining with Eq.~\eqref{eq:tupper1} and taking a slightly looser bound, Eq.~\eqref{eq:detectionprotocol} has sample complexity 
\begin{equation}\label{eq:tOmega}
    t =\O\left(n^{1-\gamma}\left[1+\log \frac{1}{\eta}\right]\right),
\end{equation}
concluding the proof of the upper bound Eq.~\eqref{eq:detectionscaling} in Theorem~\ref{thm:detection}.\par

We note that the onsite probe set
$\mathcal P=\{X_i,Y_i,Z_i\}_{i=1}^n$,
considered in the main text, admits a particularly simple
construction. Independently measuring each of two copies
in random single-site Pauli bases produces outcome vectors
$\vec x,\vec x'\in\mathbb R^{3n}$, with
$x_{i\alpha}=\mathbbm{1}[B_i=\alpha]s_i$.
Defining $\vec z=3(\vec x-\vec x')/\sqrt{2}$, we have
$\mathbb E[\vec z\vec z^\top]=C+2I$.
Thus $t$ physical copies give the estimator
$\widehat C=(2/t)\sum_{r=1}^{t/2}
\vec z_r\vec z_r^\top-2I$.

\subsubsection{Lower bound}
\label{sec:detectionlowerbound}

\noindent Next, we turn to the lower bound in Theorem~\ref{thm:detection}; we wish to show that $t= \Omega(n^{1-\gamma})$ trials are also necessary, and hence the sample complexity obtained previously is essentially optimal. We leave open the interesting question of whether the sample complexity can be improved assuming additional structure, such as for quantum critical states.  \par 

We will proceed by constructing a pair of states, $\rho_0$ and $\rho_1$ such that $\rho_0^{\otimes t}$ and $\rho_1^{\otimes t}$ are very close in trace distance and yet have very different variances. This will imply a lower bound using the Holevo-Helstrom theorem. \par 

On $n$ qubits, for some constant $c>0$ and $0<\gamma\leq 1$, define $\ket{\psi_1} = \sqrt{1-\epsilon}\ket{0^n}+\sqrt{\epsilon}\ket{1^n}$ with $\epsilon = \frac{c}{2}n^{\gamma-1}$, with $n$ large enough that $\epsilon\leq 1/2$. When $\gamma=1$, assume $c\leq 1$. We consider
\begin{equation}\label{eq:detectionrhos}
    \rho_0 = \ket{0^n}\!\bra{0^n},\qquad \rho_1 = \ket{\psi_1}\!\bra{\psi_1}
\end{equation}
along with the probe set $\mathcal{P}=\{Z_1,\ldots, Z_n\}$.\par 
We first show $\rho_0$ satisfies Hypothesis 1 and $\rho_1$ satisfies Hypothesis 2. To see this, note in $\rho_0$, every $Z_i$ has a definite value, and hence its correlation matrix $C_0$ vanishes, $\lambda_{\star}(C_0)=0$, and $\rho_0$ satisfies Hypothesis 1. For $\rho_1$, we have $\langle Z_i\rangle = 1-2\epsilon$ and $\langle Z_iZ_j\rangle = 1$ for every $i,j$. Therefore $\langle Z_iZ_j\rangle - \langle Z_i\rangle\langle Z_j\rangle = 4\epsilon(1-\epsilon)$. Hence its correlation matrix $C_1$ is $4\epsilon(1-\epsilon) J$, where $J$ is the matrix with each entry equal to one. The only nonzero eigenvalue is $\lambda_{\star}(C_1) = 4\epsilon(1-\epsilon)n = 2c n^{\gamma}(1-\epsilon) \geq cn^\gamma$, so $\rho_1$ satisfies Hypothesis 2. \par 
The two states thus have very different dominant variances. Nevertheless, they are close as quantum states, as we now show. Suppose some learning protocol uses $t$ copies and discriminates between the two hypotheses with success probability at least $2/3$. By the Holevo-Helstrom theorem, the optimal success probability for discriminating two states $\sigma_0$ and $\sigma_1$, given with equal prior probability, is $\frac12 + \frac14|\sigma_0-\sigma_1|_1$, where $|\cdot|_1$ denotes trace distance~\cite{helstrom1969quantum}. In our case, therefore, a success probability of $2/3$ requires
\begin{equation}
    \frac12 \left| \rho_0^{\otimes t}-\rho_1^{\otimes t}\right|_1 \geq \frac13. 
\end{equation}
This trace distance can be evaluated straightforwardly: 
\begin{equation}
    \frac12 \left|\rho_0^{\otimes t}-\rho_1^{\otimes t}\right|_1 = \sqrt{1-|\langle 0^n|\psi_1\rangle|^{2t}} = \sqrt{1-(1-\epsilon)^t}\leq \sqrt{t\epsilon}
\end{equation}
where in the last step we used Bernoulli's inequality $1-(1-\epsilon)^t\leq t\epsilon$. Consequently, a success probability of at least $2/3$ requires $\sqrt{t\epsilon}\geq\frac13$,
or equivalently
\begin{equation}
\begin{aligned}
t \geq
\frac{1}{9\epsilon} =
\frac{2}{9c}n^{1-\gamma}.
\end{aligned}
\end{equation}
Thus any detection protocol requires $t=\Omega(n^{1-\gamma})$ copies in the worst case. This argument allows for any quantum experiment on $\rho_0^{\otimes t},\rho_1^{\otimes t}$, and hence the lower bound continues to hold even if the protocol uses arbitrary collective, entangled measurements across all $t$ copies. This proves the lower bound in Theorem~\ref{thm:detection}.

\subsection{Discovery}
\label{sec:discovery}
\subsubsection{Upper bound}

\noindent In this section, we prove Theorem~\ref{thm:discovery}. The objective is to recover a unit vector $\hat{\vec u}\in \mathbb{R}^m$ such that the expectation value of the correlation matrix $C$ in $\hat{\vec u}$ is at least $(1-\delta)$ times the largest eigenvalue: 
\begin{equation}\label{eq:discoveryobjective}
    \hat{\vec u}^\top C\hat{\vec u} \geq (1-\delta)\lambda_{\star}(C)
\end{equation}
for fixed $0< \delta \ll 1$. Recall this implies $O_{\hat{\vec u}} = \sum_{a=1}^m \hat u_a  O_a$ has variance $\mathrm{Var}(O_{\hat{\vec u}}) \geq (1-\delta) \lambda_{\star}(C)$, and is, in this sense, a dominant fluctuation of $\rho$. \par 

We will use the randomized measurement primitive of Sec.~\ref{sec:detection}. Each trial produces $\vec y_r\in \mathbb{R}^m$ and we define
\begin{equation}
    \Sigma = \mathbb{E}[\vec y\vec y^\top],\quad \widehat \Sigma = \frac1t \sum_{r=1}^t \vec y_r\vec y_r^\top
\end{equation}
for $t$ trials. Our learning protocol will output a top eigenvector $\hat{\vec u}$ of $\widehat\Sigma$. We must account for two errors: the error in approximating $\Sigma$ by $\widehat\Sigma$, and the error in approximating $C$ by (a rescaled version of) $\Sigma$. \par 

For the problem of detection, it was sufficient that the largest eigen\textit{value} of $\Sigma$ distinguished the two hypotheses. For discovery, we must show that a top eigenvector of $\Sigma$
has nearly maximal variance with respect to $C$. Recall that $\Sigma$ is a masked version of $C$: in the notation defined near Eq.~\eqref{eq:sigmamaskC}, $\Sigma = \mathsf{M}\circ C$ with $\mathsf{M}=\mathbb{E}[\mathsf{i}_a\mathsf{i}_b]$. To bound the error, it will be convenient to define the following set of pairs with overlapping support:
\begin{equation}\label{eq:pairset}
\mathcal E
=
\left\{
(a,b):
\mathrm{supp}(O_a)\cap\mathrm{supp}(O_b)\neq\varnothing \\,\, 
\mathrm{, for}\,\,  O_a,O_b\in \mathcal{P}\right\}.
\end{equation}
By assumption, for each $a$ there are at most $\mathfrak{d}\sim \O(1)$ values of $b$ such that $(a,b)\in \mathcal{E}$, and whenever $(a,b) \not\in \mathcal{E}$ we have $\mathsf{M}_{ab} = \mathbb{E}[\mathsf{i}_a]\mathbb{E}[\mathsf{i}_b] = p^2$. It follows that we can write
\begin{equation}\label{eq:SigmapsquaredCplusL}
    \Sigma = p^2 C + \mathsf{L}
\end{equation}
where $\mathsf{L}$ is a `matrix of local corrections' with entries
\begin{equation}
    \mathsf{L}_{ab} = \begin{cases}
        (\mathsf{M}_{ab}-p^2)C_{ab}, & (a,b)\in\mathcal{E}\\
        0 & (a,b)\not\in \mathcal{E}
    \end{cases}.
\end{equation}
Each row of $\mathsf{L}$ has at most $\mathfrak{d}\sim \O(1)$ nonzero entries. We now bound $\|\mathsf{L}\|$. Since $C\succeq 0$, its entries satisfy $|C_{ab}|^2\leq C_{aa}C_{bb}$. Moreover, $C_{aa} = \mathrm{Var}(O_a)\leq 1$ and thus $|C_{ab}|\leq 1$. Also, we have $|\mathsf{M}_{ab}-p^2|\leq 1$. Therefore each entry of $\mathsf{L}$ is bounded in magnitude by unity: $|\mathsf{L}_{ab}|\leq 1$. For any real vector $\vec v$, we thus have
\begin{equation}
    |\vec v^\top \mathsf{L}\vec v| \leq \sum_{(a,b)\in \mathcal{E}} |v_a||v_b| \leq \frac12 \sum_{(a,b)\in\mathcal{E}}(v_a^2+v_b^2) \leq \mathfrak{d}\|\vec v\|_2^2
\end{equation}
and hence $\|\mathsf{L}\|\leq \mathfrak{d}\sim \O(1)$. In contrast, the dominant variance is promised to satisfy $\lambda_{\star}(C) \geq c n^\gamma$, which we will use to show that $\mathsf{L}$ is a negligible correction at large $n$. At this stage, it is useful to establish a basic relation between operator difference norm and top eigenvectors.
\begin{lemma}[Top eigenvectors and the operator norm] Let $A$ and $\widehat A$ be real symmetric matrices and let $\hat{\vec u}$ be a unit top eigenvector of $\widehat A$. Then $\lambda_{\star}(A) -\hat{\vec u}^\top A\hat{\vec u} \leq 2\|\widehat A-A\|.$
\label{lem:topop}
\end{lemma}
\begin{proof}
Let $\vec u_*$ be a unit top eigenvector of $A$. We have
\begin{equation}
\begin{aligned}
\lambda_{\star}(A)
-
\hat{\vec u}^{\top}A\hat{\vec u}
&=
\vec u_*^{\top}A\vec u_*
-
\hat{\vec u}^{\top}A\hat{\vec u}\\
&=
\vec u_*^{\top}(A-\widehat A)\vec u_*
+
\left(
\vec u_*^{\top}\widehat A\vec u_*
-
\hat{\vec u}^{\top}\widehat A\hat{\vec u}
\right)+
\hat{\vec u}^{\top}(\widehat A-A)\hat{\vec u}.
\end{aligned}
\end{equation}
The middle term is nonpositive because $\hat{\vec u}$ maximizes the expectation value of $\widehat A$ by assumption. Moreover, the first and third terms are each upper bounded by $\|\widehat A-A\|$, from which the result follows.
\end{proof}
\noindent It is clear a top eigenvector of $\widehat \Sigma$ is a top eigenvector of $p^{-2}\widehat \Sigma$. Hence, by Eq.~\eqref{eq:SigmapsquaredCplusL} and Lemma~\ref{lem:topop} we have
\begin{equation}
\label{eq:twoerrorsources}
\begin{aligned}
    \|p^{-2} \widehat\Sigma - C\| &\leq p^{-2}\|\widehat\Sigma-\Sigma\| + p^{-2}\|\mathsf{L}\| \\
    &\leq p^{-2}\|\widehat\Sigma-\Sigma\| + p^{-2} \mathfrak{d}. 
\end{aligned}
\end{equation}
 It remains to bound $\|\widehat\Sigma - \Sigma\|$, the error in estimating $\Sigma$ by $\widehat\Sigma$. We do so using matrix concentration tools (Lemma~\ref{lem:concentrationtools}). We define the independent random matrices $X_r = \vec y_r \vec y_r^\top$ and $E_r=X_r-\Sigma$. By Lemma~\ref{lem:REP}, we have $0\preceq X_r \preceq 2mI$ and $0\preceq \Sigma \preceq p\lambda_{\star}(C)I\preceq 2mI$. Therefore we have $\|E_r\|\leq 2m$. Moreover, $\mathbb{E}[E_r]=0$ and
\begin{equation}
    \begin{aligned}
        \mathbb{E}[E_r^2] &= \mathbb{E}[(X_r-\Sigma)^2] \\
        &= \mathbb{E}[X_r^2]-\Sigma^2\\
        &\preceq \mathbb{E}[X_r^2]\\
        &\preceq 2m\Sigma 
    \end{aligned}
\end{equation}
where in the last step, we've used $X_r^2= \|\vec y_r\|_2^2 X_r\preceq 2m X_r$ and $\mathbb{E}[X_r]=\Sigma$. Therefore, using $\Sigma \preceq p\lambda_{\star}$, 
\begin{equation}
    \left|\sum_{r=1}^t \mathbb{E}[E_r^2]\right|\leq 2mt\|\Sigma\| \leq 2mtp\lambda_{\star}(C). 
\end{equation}
We now apply Lemma~\ref{lem:concentrationtools}(3). For $\varepsilon>0$, we obtain
\begin{equation}    \mathbb{P}\left[\left\|\widehat\Sigma -\Sigma \right\|\geq \varepsilon\right] \leq 2m \exp\left( -\frac{t\varepsilon^2}{4mp\lambda_{\star}(C)+\frac43m\varepsilon}\right).
\end{equation}
Let us choose $\varepsilon=\delta p^2\lambda_{\star}(C)/8$. This corresponds to an error of at most $\delta\lambda_{\star}(C)/8$ in the estimation of $\hat{\vec u}^\top C\hat{\vec u}$ in the objective, Eq.~\eqref{eq:discoveryobjective}. Using $p\leq 1$ and $\delta \leq 1/4$, we may write
\begin{equation}
    \mathbb{P}\left[\|\widehat\Sigma-\Sigma\|\geq \frac{\delta p^2\lambda_{\star}}{8}\right] \leq 2m \exp\left(-a_1 \frac{t\delta^2p^3\lambda_{\star}(C)}{m}\right)
\end{equation}
for some $\O(1)$ constant $a_1>0$. In order for the right-hand side to be at most $\eta$, it suffices to take 
\begin{equation}
    t\geq a_2 \frac{m}{\delta^2p^3\lambda_{\star}(C)}\log\frac{2m}{\eta}
\end{equation}
for some $\O(1)$ constant $a_2>0$. Then with probability at least $1-\eta$, the estimation error satisfies
\begin{equation}
    p^{-2}\|\widehat\Sigma -\Sigma\| \leq \frac{\delta\lambda_{\star}(C)}{8}.
\end{equation}
Moreover, since $\|\mathsf{L}\|\leq \mathfrak{d}$ and $\lambda_{\star}(C)\geq cn^\gamma$, for sufficiently large $n$ we also have 
\begin{equation}
    p^{-2} \|\mathsf{L}\|\leq p^{-2}\mathfrak{d}\leq \frac{\delta \lambda_{\star}(C)}{8}.
\end{equation}
More explicitly, it is enough to require $cn^\gamma \geq \frac{8p^{-2}\mathfrak{d}}{\delta}$. Next, combining the two error sources using Eq.~\eqref{eq:twoerrorsources} gives us
\begin{equation}
    \|p^{-2}\widehat\Sigma-C\|\leq \frac{\delta\lambda_{\star}(C)}{4}.
\end{equation}
We can now apply Lemma~\ref{lem:topop} with $A=C$ and $\widehat A = p^{-2} \widehat \Sigma$. Since $\hat{\vec u}$ is a top eigenvector of $p^{-2}\widehat \Sigma$, we obtain
\begin{equation}
    \lambda_{\star}(C)-\hat{\vec u}^\top C\hat{\vec u} \leq 2\|p^{-2}\widehat \Sigma - C\|\leq \frac{\delta\lambda_{\star}(C)}{2} \leq \delta \lambda_{\star}(C).
\end{equation}
Therefore, Eq.~\eqref{eq:discoveryobjective} holds as desired. \par 

Finally, using $m=\O(n), p=3^{-k}$, and the guarantee that $\lambda_{\star}(C)\geq cn^\gamma$, we see that this procedure has sample complexity $t\geq a_3 \frac{n^{1-\gamma}}{\delta^2}\log \frac{n}{\eta}$ for an $\O(1)$ constant $a_3>0$ (which may depend on $k,c,$ and $\mathfrak{d}$ but not $n,\eta,$ or $\delta$). Hence this protocol gives an upper bound of 
\begin{equation}
    \O\left(\frac{n^{1-\gamma}}{\delta^2}\log\frac{n}{\eta}\right)
\end{equation}
for the sample complexity of the discovery problem, proving the upper bound in Theorem~\ref{thm:discovery}. 

\par 

We now prove Corollary~\ref{cor:constantcopy}. When $\gamma=1$, the logarithmic factor
arising due to the matrix-Bernstein bound can be
circumvented. Recall
$\widehat\Sigma=t^{-1}\sum_{r=1}^t
\vec y_r\vec y_r^\top$ and
$\|\vec y_r\|^2\leq 2m$. Consequently,
\begin{equation}
\begin{aligned}
\mathbb E[\|\widehat\Sigma-\Sigma\|_{\rm F}^2]
&=\frac{1}{t}
\mathbb E[\|\vec y\vec y^\top-\Sigma\|_{\rm F}^2]\\
&\leq \frac{1}{t}\mathbb E[\|\vec y\|^4]
\leq \frac{4m^2}{t}.
\end{aligned}
\end{equation}
Moreover, changing one trial changes
$\|\widehat\Sigma-\Sigma\|_{\rm F}$
by at most $4m/t$. McDiarmid's inequality~\cite{mcdiarmid1989bounded} therefore gives, with probability at least
$1-\eta$,
\begin{equation}
\|\widehat\Sigma-\Sigma\|
\leq \|\widehat\Sigma-\Sigma\|_{\rm F}
\leq
\frac{2m}{\sqrt t}
\left(1+\sqrt{2\log(1/\eta)}\right).
\end{equation}
Recall also that
$\Sigma=p^2 C+\mathsf L$,
where $p=3^{-k}$ and
$\|\mathsf L\|\leq\mathfrak d=\O(1)$.
It follows that
\begin{equation}
\|p^{-2}\widehat\Sigma-C\|
\leq
\frac{1}{p^2}\left[
\frac{2m}{\sqrt t}
\left(1+\sqrt{2\log(1/\eta)}\right)
+\mathfrak d
\right].
\end{equation}
Since $m=\O(n)$ and $\lambda_\star\geq cn$,
for sufficiently large $n$ we have
$p^{-2}\mathfrak d\leq\delta\lambda_\star/4$.
Choosing
\begin{equation}
t=\O\left(
\frac{1+\log(1/\eta)}{\delta^2}
\right)
\end{equation}
with sufficiently large constants ensures
$\|p^{-2}\widehat\Sigma-C\|
\leq\delta\lambda_\star/2$.
Lemma~\ref{lem:topop} then implies $\widehat{\vec u}^{\,\top}C\widehat{\vec u}
\geq(1-\delta)\lambda_\star$, as desired.

\subsubsection{Lower bound}
\label{sec:discoverylowerbound}

\noindent We now prove the lower bound in Thm.~\ref{thm:discovery}. As in Sec.~\ref{sec:detectionlowerbound}, we construct two states with different dominant fluctuations that nevertheless require many copies to distinguish. We consider $\mathcal P=\{Z_1,\ldots,Z_n\}$, with $n$ even. We choose orthogonal vectors $\vec s,\vec\tau\in\{\pm1\}^n$ and write $\hat{\vec s}=\vec s/\sqrt n$, $\hat{\vec\tau}=\vec\tau/\sqrt n$. Let $\ket{\vec s}$ denote the product state with $Z_i\ket{\vec s}=s_i\ket{\vec s}$, and define
\begin{equation}
\rho_{\vec s}=\frac12\left(
\ket{\vec s}\bra{\vec s}
+\ket{-\vec s}\bra{-\vec s}
\right),
\end{equation}
and similarly for $\rho_{\vec\tau}$. For $0<\delta\leq1/64$, consider the two states
\begin{equation}
\label{eq:discoveryhardstates}
\rho_\pm=(1-\varepsilon)\frac{I}{2^n}
+\varepsilon\left[
\left(\frac12\pm16\delta\right)\rho_{\vec s}
+\left(\frac12\mp16\delta\right)\rho_{\vec\tau}
\right],
\end{equation}
where $\varepsilon=\frac12n^{\gamma-1}$. These two states have the following adversarial properties: with probability $1-\varepsilon$, measurements in these states are unstructured, while with much smaller probability $\varepsilon$, they contain one of two vectors $\vec s,\vec \tau$. $\rho_+$ and $\rho_-$ differ only in which sign vector is slightly more likely. \par 
Our next step is to compute the correlation matrices of $\rho_{\pm}$. We note each $Z_i$ has zero expectation in either of $\rho_{\pm}$. Straightforward calculation gives
\begin{equation}
    C_{\pm} = (1-\varepsilon)I + \varepsilon n\left[\left(\frac12 \pm 16 \delta\right)\hat{\vec s}\hat{\vec s}^\top + \left(\frac12 \mp 16\delta\right)\hat{\vec\tau}\hat{\vec\tau}^\top\right].
\label{eq:Cplusminus}
\end{equation}
Since $\hat{\vec s}$ and $\hat{\vec \tau}$ are orthonormal, the top eigenvector of $C_+$ is $\hat{\vec s}$ with eigenvalue $\alpha = (1-\varepsilon) + \varepsilon n\left(\frac12 +16\delta\right) = 1-\frac12 n^{\gamma-1} + n^{\gamma}\left(\frac14 + 8\delta\right)$. The eigenvalue of $C_+$ under $\hat{\vec \tau}$ is slightly smaller: $\beta = 1-\frac12 n^{\gamma-1} + n^{\gamma}\left(\frac14 - 8\delta\right)$. In particular, we note that
\begin{equation}\label{eq:alphaminusbeta}
    \alpha-\beta = 16\delta n^\gamma
\end{equation}
and moreover that $\alpha = \Theta(n^\gamma)$, with $\alpha \leq n^\gamma$ for sufficiently large $n$. All remaining eigenvalues of $C_+$ are equal to $1-\varepsilon$. The matrix $C_-$ has the same spectrum, but its top eigenvector is $\hat{\vec \tau}$. \par 

Next, suppose that a unit vector $\hat{\vec u}$ satisfies 
\begin{equation}
    \hat{\vec u}^\top C_+ \hat{\vec u} \geq (1-\delta)\alpha. 
\end{equation}
Every eigenvalue of $C_+$ other than the top eigenvalue has magnitude at most $\beta$. Hence $ \hat{\vec u}^\top C_+ \hat{\vec u} \leq \alpha (\hat{\vec u}\cdot  \hat{\vec s})^2+\beta (1-(\hat{\vec u}\cdot  \hat{\vec s})^2).$ Combining these inequalities gives us $1-(\hat{\vec u}\cdot  \hat{\vec s})^2 \leq \frac{\delta \alpha}{\alpha-\beta}$. Together with Eq.~\eqref{eq:alphaminusbeta} and $\alpha \leq n^\gamma$, we have $1-(\hat{\vec u}\cdot  \hat{\vec s})^2 \leq \frac{1}{16}$ and hence the output vector $\hat{\vec u}$ of any successful discovery protocol on $\rho_+$ satisfies 
\begin{equation}
    (\hat{\vec u}\cdot \hat{\vec s})^2 \geq \frac{15}{16}. 
\end{equation}
By the same argument for $C_-$, any successful output vector $\hat{\vec u}$ for $\rho_-$ satisfies 
\begin{equation}
     (\hat{\vec u}\cdot \hat{\vec \tau})^2 \geq \frac{15}{16}.
\end{equation}
Since $\hat{\vec s} \perp \hat{\vec \tau}$, these two conditions are mutually exclusive. Therefore, we can distinguish $\rho_+$ and $\rho_-$ by running any putative discovery algorithm and checking whether its output has larger squared overlap with $\hat{\vec s}$ or $\hat{\vec \tau}$. Hence any algorithm which succeeds with probability at least $2/3$ also distinguishes $\rho_+$ from $\rho_-$ with probability at least $2/3$. \par

It remains to bound the number of copies needed for this discrimination. By the Holevo--Helstrom theorem, distinguishing $\rho_+^{\otimes t}$ and $\rho_-^{\otimes t}$ with success probability at least $2/3$ requires
\begin{equation}
\frac12\|\rho_+^{\otimes t}-\rho_-^{\otimes t}\|_1
\geq\frac13.
\end{equation}
On the other hand, quantum Pinsker's inequality~\cite{hiai1981sufficiency} and additivity of relative entropy give
\begin{equation}
\label{eq:pinsker}
\frac12\|\rho_+^{\otimes t}-\rho_-^{\otimes t}\|_1
\leq
\sqrt{\frac{t}{2}D_{\mathrm{KL}}(\rho_+\|\rho_-)},
\end{equation}
where $D_{\mathrm{KL}}$ denotes quantum relative entropy, which reduces to the ordinary Kullback--Leibler divergence for diagonal states. Using joint convexity of relative entropy and the orthogonality $\rho_{\vec s}\rho_{\vec\tau}=0$, we obtain
\begin{equation}
\begin{aligned}
D_{\mathrm{KL}}(\rho_+\|\rho_-)
&\leq \varepsilon\left[
\left(\frac12+16\delta\right)
\log\frac{\frac12+16\delta}{\frac12-16\delta}
+
\left(\frac12-16\delta\right)
\log\frac{\frac12-16\delta}{\frac12+16\delta}
\right]\\
&=32\varepsilon\delta
\log\frac{1+32\delta}{1-32\delta}\\
&\leq4096\varepsilon\delta^2
=2048\delta^2n^{\gamma-1},
\end{aligned}
\end{equation}
where we used $\log[(1+x)/(1-x)]\leq4x$ for $0\leq x\leq1/2$, recalling $\delta\leq1/64$.

Combining these bounds gives
\begin{equation}
\frac13
\leq
\frac12\|\rho_+^{\otimes t}-\rho_-^{\otimes t}\|_1
\leq32\delta\sqrt{tn^{\gamma-1}},
\end{equation}
which requires
\begin{equation}
t\geq\frac{1}{9216\delta^2}n^{1-\gamma}.
\end{equation}
Hence discovery requires $\Omega(n^{1-\gamma}/\delta^2)$ copies in the worst case, even allowing arbitrary collective measurements. This proves the lower bound in Theorem~\ref{thm:discovery}.

\section{Hierarchy of fluctuation learning tasks}
\label{sec:hierarchy}

\noindent It is natural to ask whether the dominant fluctuation learning task, which centered on two-point correlations, can be generalized to $j$-point correlations for $j\neq 2$. We now show that detection and discovery can indeed be generalized. However, their efficiency guarantees do not generalize to $j>2$. \par 

Let $\mathcal{P}$ comprise Pauli operators and let $\rho$ be an $n$-qubit quantum state. We define the $j$-point correlation tensor as
\begin{equation}
\label{eq:Ctensor}
C_{a_1\ldots a_j} = \left\langle O_{\{a_1}\cdots O_{a_j\}}\right\rangle_{\mathrm{c}}
\end{equation}
where the expectation is in $\rho$, $\mathrm{c}$ denotes \textit{connected}, and $\{\cdots\}$ denotes symmetrization of the indices $a_i$. This reduces to the correlation matrix for $j=2$. We note that the choice to symmetrize the indices may not be necessary for an interesting physical setup, and a non-symmetrized or antisymmetrized version of the above could reveal other interesting aspects of $\rho$, though we do not pursue these further here.\par 

We may then define, for $\hat{\vec u}$ a unit vector, 
\begin{equation}
    \lambda_\star = \max_{\hat{\vec u}} C_{a_1\ldots a_j} \hat u_{a_1} \cdots \hat u_{a_j},\quad \hat{\vec u}^\star = \arg\max_{\hat{\vec u}} C_{a_1\ldots a_j} \hat u_{a_1} \cdots \hat u_{a_j},\quad O_\star = \sum_a \hat u_a^\star O_a.
\label{eq:objective}
\end{equation}
We refer to $\lambda_\star$ as the dominant fluctuation strength and to $O_\star$ as the dominant fluctuation. \par

We define a \textbf{detection} task as before. Assume we are promised either $\lambda_\star \sim \O(1)$ or $\lambda_\star = \Omega(n^\gamma)$, with $\gamma >0$. The task is to decide which is the case as efficiently as possible, with probability at least $1-\eta$. We also define a \textbf{discovery} task as before, where the object is to find an $O_{\hat{\vec u}} = \sum_a \hat u_a O_a$ such that $C_{a_1\ldots a_j} \hat u_{a_1} \cdots \hat u_{a_j} \geq (1-\delta) \lambda_\star$ with probability at least $1-\eta$, for fixed $\delta >0$. For discovery, we may additionally impose
$\lambda_\star=\Omega(n^\gamma)$ for some $\gamma>0$, but the $j=3$ hardness theorem below does not impose this. \par 

\begin{figure}[t]
\centering
\begin{tikzpicture}[font=\footnotesize,m/.style={font=\normalsize},w/.style={white,line width=.4pt},f/.style={dfsteel,line width=.7pt},
  a/.style={-{Stealth[length=2mm,width=1.6mm]},line width=.7pt},s/.style={-{Stealth[length=1.6mm,width=1.3mm]},dfink,line width=.7pt}]
\fill[dfpale,rounded corners=4pt] (-.35,-.75) rectangle (9.35,2.55);
\fill[dfgrey!22,rounded corners=4pt] (9.7,-.75) rectangle (16,2.55);
\begin{scope}[x=.25cm,y=.25cm]
  \fill[white] (1.3,0) rectangle (2.3,6) (18.8,0) rectangle (24.8,6) (40.1,0) rectangle (46.1,6);
  \foreach \o [count=\n from 0] in {.32,.49,.95,.78,.12,.55} \fill[dfsteel,opacity=\o] (1.3,5-\n) rectangle ++(1,1);
  \foreach \X/\L in {18.8/{.90,.46,.24,.53,.18,.41,.46,.69,.20,.42,.16,.35,.24,.20,.41,.22,.10,.16,
    .53,.42,.22,.79,.16,.36,.18,.16,.10,.16,.35,.14,.41,.35,.16,.36,.14,.60},
    40.1/{.24,.44,.37,.23,.27,.82,.76,.39,.65,.13,.79,.50,.72,.31,.38,.36,.83,.42,
    .47,.82,.78,.40,.33,.71,.18,.39,.76,.79,.28,.16,.69,.57,.28,.48,.15,.63}}
    \foreach \o [count=\n from 0] in \L \fill[dfsteel,opacity=\o] ({\X+int(\n/6)},{5-mod(\n,6)}) rectangle ++(1,1);
  \foreach \X/\W in {1.3/1,18.8/6,40.1/6} \draw[w,shift={(\X,0)}] (0,0) grid[step=1] (\W,6);
  \draw[f] (1.3,0) rectangle (2.3,6) (18.8,0) rectangle (24.8,6);
\end{scope}
\foreach \o [count=\n from 0] in {.42,.52,.15,.49,.32,.40,.30,.48,.44,.47,.14,.24,.14,.33,.39,.17,.50,.39,
    .40,.46,.66,.45,.16,.19,.52,.29,.55,.41,.33,.54,.21,.27,.28,.35,.64,.59}
  \fill[dfsteel,opacity=\o] ({10.025+.25*int(\n/6)+.0917*mod(\n,6)},{1.5+.07*mod(\n,6)}) -- ++(.25,0) -- ++(.0917,.07) -- ++(-.25,0) -- cycle;
\foreach \o [count=\n from 0] in {.59,.48,.10,.27,.40,.64,.32,.43,.61,.30,.55,.46,.42,.48,.39,.17,.64,.68,
    .60,.31,.48,.56,.14,.57,.15,.66,.24,.68,.24,.42,.60,.69,.52,.60,.34,.55}
  \fill[dfsteel,opacity=\o] ({11.525+.0917*int(\n/6)},{1.5-.25*mod(\n,6)+.07*int(\n/6)}) -- ++(.0917,.07) -- ++(0,-.25) -- ++(-.0917,-.07) -- cycle;
\foreach \kk in {1,...,5}{\draw[w] ({10.025+.091667*\kk},{1.5+.07*\kk}) -- ++(1.5,0); \draw[w] ({11.525+.091667*\kk},{.07*\kk}) -- ++(0,1.5);
  \draw[w] ({10.025+.25*\kk},1.5) -- ++(.55,.42); \draw[w] (11.525,{1.5-.25*\kk}) -- ++(.55,.42);}
\draw[f,line join=round] (10.025,0) -- ++(1.5,0) -- ++(.55,.42) -- ++(0,1.5) -- ++(-1.5,0) -- ++(-.55,-.42) -- cycle;
\draw[f,line join=round] (10.025,1.5) -- ++(1.5,0) -- ++(0,-1.5) (11.525,1.5) -- ++(.55,.42);
\foreach \xa/\xb in {.775/1.35,6.4/6.8,12.275/12.75} \draw[a] (\xa,.75) -- (\xb,.75);
\foreach \cc in {2.55,8,13.95} \fill[white] (\cc,1.03) circle(.78);
\foreach \px/\py/\rot/\bb/\sh in {2.840/1.337/46.7/0.155/100,7.710/0.723/-133.3/0.155/35,8.290/1.337/46.7/0.155/100,14.278/1.565/58.5/0.105/21,13.471/0.505/-132.4/0.064/17,14.495/0.643/-35.4/0.088/70,13.297/0.976/-175.3/0.094/55,13.622/1.595/120.1/0.095/45,14.162/1.263/47.7/0.170/100,13.884/0.735/-102.6/0.172/50}
  \shade[inner color=dfsteel!\sh!white,outer color=white,rotate around={\rot:(\px,\py)}] (\px,\py) ellipse[x radius=\bb,y radius=.187];
\foreach \cc in {2.55,8,13.95}{
  \draw[dfgrey,line width=.4pt,dash pattern=on 1.4pt off 1.2pt] ({\cc+.78},1.03) arc(0:180:.78 and .241);
  \draw[dfgrey,line width=.4pt] ({\cc-.78},1.03) arc(180:360:.78 and .241);}
\foreach \cc/\px/\py in {2.55/2.828/1.325,8/8.278/1.325,13.95/14.153/1.253} \draw[s] (\cc,1.03) -- (\px,\py);
\draw[s,dash pattern=on 1.4pt off 1.1pt] (8,1.03) -- (7.722,.735);
\foreach \cc in {2.55,8,13.95}{\fill[dfink] (\cc,1.03) circle(.9pt); \draw[dfsteel,line width=.8pt] (\cc,1.03) circle(.78);}
\foreach \px/\jj in {1.938/1,7.225/2,13/3} \node[m] at (\px,-.45) {$j=\jj$};
\node[m,text=black!55] at (15.55,.75) {$\cdots$};
\node[m,anchor=base] at (.45,1.7) {$\mu_a$};
\node[m,anchor=base] at (5.45,1.7) {$C_{ab}$};
\node[m,anchor=base] at (11.05,2.12) {$C_{abc}$};
\end{tikzpicture}
\caption{\textbf{Hierarchy of fluctuation learning tasks.} The $j$th task is set by the connected $j$-point tensor Eq.~\eqref{eq:Ctensor}. We illustrate these schematically, along with a sphere of unit vectors $\hat{\vec u}$, shaded by the objective being maximized in Eq.~\eqref{eq:objective}. For $j=1$ there is a single maximum, along $\vec\mu$ (see text). For $j=2$ the maxima are the antipodal pair $\pm\hat{\vec u}_\star$. For $j=3$ (and conjecturally $j>3$) the objective has competing local maxima, as in the spherical $3$-spin glass, and can be hard to optimize.}
\label{fig:supp_hierarchy}
\end{figure}
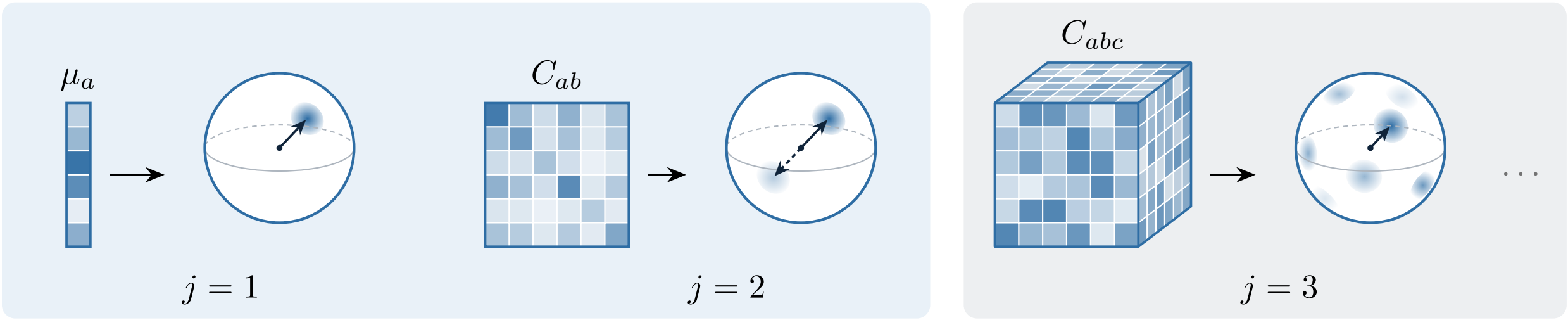

In this section, we establish the following (summarized in Fig.~\ref{fig:supp_hierarchy}): 
\begin{enumerate}
\item $j=1$ is handled straightforwardly in a manner which resembles the $j=2$ case for both detection and discovery.

\item For $j>2$, discovery involves higher-order tensor optimization, which is generally hard. For $j=3$, we prove that solving discovery is computationally hard under the Satisfiability Hypothesis~\cite{stearns1990power,harrow2013testing}.
\end{enumerate}
Therefore, viewed in context of this hierarchy of learning tasks, $j=2$ was the ``sweet spot": large enough to capture nontrivial physical information but small enough to be computationally tractable. In contrast, $j=1$ deals with maximizing expectation values $\langle O_{\hat{\vec u}}\rangle^2$, which are present already on ordinary ferromagnets and do not require any quantum fluctuations or macroscopic entanglement, and $j=3$ (and, conjecturally, $j>3$) is computationally hard in the worst case. We leave open the tractability of $j>2$ for the average case or physically structured cases.  \par 

We'll refer to the $j=1$ case as ``learning the largest expectation." It complements the $j=2$ case in the context of order parameter discovery. So far, we've assumed that in the event of discrete spontaneous symmetry breaking and long-range order, the ground state is the cat state (i.e. the even superposition of symmetry-broken states), which leads to macroscopic entanglement and $\lambda_\star \sim n$. While this is true in finite-size systems, decoherence and tiny symmetry-breaking fields collapse this state onto a true symmetry broken state with $\lambda_\star \sim \O(1)$. Such a state would not be identified by our $j=2$ detection task. However, this is inessential, and the remedy is to augment our protocols with those for $j=1$.\par 

Our detection and discovery protocols for $j=1$ are interesting in their own right. The discovery problem resembles a recently proposed open problem of finding the Pauli $O$ with maximal $|\tr(\rho O)|$ (i.e., the ``heaviest" Pauli)~\cite{hinsche2025efficient} which was solved in Ref.~\cite{cifuentes2026complexity}, which showed that even deciding whether there exists an $O$ with $|\tr(\rho O)|\geq \varepsilon$ or $|\tr(\rho O)|\leq \varepsilon/2$ is computationally hard. However, here we restrict to local operators $O\in \mathcal{P}$, which renders this problem tractable. In particular, the sample complexity for detection and discovery are
\begin{equation}\label{eq:dominant_mean_sample_complexities}
    t = \Theta(n^{1-\gamma}),\qquad t= \O\left(\frac{n^{1-\gamma}}{\delta}\right),
\end{equation}
respectively. The lower bound holds even for pure states and arbitrary collective measurements, and the
upper bounds use only nonadaptive randomized single-site measurements. The most notable difference with the $j=2$ case is reduction by a factor of $(\log n)/ \delta$ for discovery. \par

The distinction between $j=2$ and $j\geq 3$ is reminiscent of spherical $p$-spin glasses: whereas the $p=2$ problem reduces to diagonalizing a matrix, $p\geq 3$ interactions produce more complicated optimization landscapes with many competing metastable states~\cite{kirkpatrick1987dynamics,crisanti1992spherical}. We make this connection precise at $j=3$, showing that the known computational hardness of tensor optimization~\cite{harrow2013testing} persists when the tensor $C_{abc}$ is constrained to be of the form Eq.~\eqref{eq:Ctensor}. $j=3$ fluctuation learning may still be tractable and interesting in structured physical settings, for instance in identifying structure constants and OPE channels in quantum critical states.

\subsection{Learning the dominant mean}

\noindent We now consider the $j=1$ case. Let $\vec\mu=(\langle O_1\rangle,\ldots,\langle O_m\rangle)$. Noting $\langle O_{\hat{\vec u}}\rangle=\hat{\vec u}\cdot\vec\mu$, define the \textit{dominant mean} \textit{(square)}
\begin{equation}
M_\star=\max_{\hat{\vec u}}\langle O_{\hat{\vec u}}\rangle^2
=\|\vec\mu\|_2^2.
\end{equation}
When $\vec\mu\neq \vec 0$, the maximizing observable is $O_\star=\sum_a\hat u_{\star,a}O_a$, with $\hat{\vec u}_\star=\vec\mu/\|\vec\mu\|_2$, up to overall sign. As before, we define detection and discovery tasks. For fixed $b,c>0$ and $0<\gamma\leq1$, the detection task is to distinguish
\begin{equation}
\label{eq:detection_M}
\text{Hypothesis 1:} \,\,\, M_\star\leq b
\qquad\qquad \text{Hypothesis 2:} \,\,\, 
M_\star\geq cn^\gamma.
\end{equation}
For discovery, given $M_\star\geq cn^\gamma$, we seek a unit vector $\hat{\vec u}$ satisfying
\begin{equation}
\label{eq:discovery_M}
\langle O_{\hat{\vec u}}\rangle^2
\geq(1-\delta)M_\star.
\end{equation}
We establish upper bounds for both tasks and a matching lower bound for detection.

\subsubsection{Upper bounds}

\noindent We use the randomized single-site Pauli measurements of Sec.~\ref{sec:detection}, now requiring only one copy of $\rho$ per trial. For each $O_a\in\mathcal P$ of weight $q_a\leq k$, we retain its measurement outcome $s_a=\pm1$, if compatible with the chosen basis, with probability $3^{q_a-k}$; thus every $O_a$ is retained with probability $p=3^{-k}$. We define $\vec X\in\mathbb R^m$ by
\begin{equation}
\label{eq:vecXdef}
X_a=
\begin{cases}
p^{-1}s_a,&O_a\text{ retained},\\
0,&\text{otherwise}.
\end{cases}
\end{equation}
Since $\mathbb E[X_a]=\langle O_a\rangle$ and $\mathbb E[X_a^2]=p^{-1}$, we have
\begin{equation}
\label{eq:mean_properties}
\mathbb E[\vec X]=\vec\mu,
\qquad
\mathbb E[\|\vec X-\vec\mu\|_2^2]
\leq\frac{m}{p}.
\end{equation}
We define the empirical mean from $t$ independent trials as
\begin{equation}
\label{eq:meanestimator}
\widehat{\vec\mu}=\frac1t\sum_{r=1}^t\vec X_r,
\end{equation}
which satisfies
$\mathbb E[\|\widehat{\vec\mu}-\vec\mu\|_2^2]\leq m/(tp)$. We note that
$\|\vec X-\vec\mu\|_2\leq2\sqrt m/p$.
A vector Bernstein inequality~\cite{smale2006online} then gives
\begin{align}
\Pr\left[
\|\widehat{\vec\mu}-\vec\mu\|_2\geq\varepsilon
\right]
&\leq
2\exp\left[
-\frac{tp\varepsilon^2}
{2(m+2\sqrt m\,\varepsilon/3)}
\right]
\label{eq:first-vector-tail}\\
&\leq
2\exp\left(
-\frac{3tp\varepsilon^2}{10m}
\right),
\label{eq:first-vector-tail-simple}
\end{align}
where the second inequality holds for $0<\varepsilon\leq\sqrt m$.

\begin{theorem}[Upper bounds for dominant mean]
\label{thm:Upper_bounds_for_dominant_mean}
Fix $b,c>0$, $0<\gamma\leq1$, and $0<\eta<1/2$. Detection can be performed with probability at least $1-\eta$ using
\begin{equation}
\mathcal O\left(
n^{1-\gamma}\log\frac1\eta
\right)
\end{equation}
copies of $\rho$. Moreover, for $0<\delta\leq1/4$, discovery can be performed with probability at least $1-\eta$ using
\begin{equation}
\mathcal O\left(
\frac{n^{1-\gamma}}{\delta}\log\frac1\eta
\right)
\end{equation}
copies. Both protocols use only randomized single-site measurements.
\end{theorem}

\begin{proof}
Let $S=\sqrt{cn^\gamma}$ and take $n$ sufficiently large that $S\geq4\sqrt b$. We first consider detection. Applying Eq.~\eqref{eq:first-vector-tail-simple} with $\varepsilon=S/4$, we find that
\begin{equation}
\label{eq:muhatminusmuleqSover4}
\|\widehat{\vec\mu}-\vec\mu\|_2<\frac S4
\end{equation}
with probability at least $1-\eta$, provided $t\geq\frac{160m}{3pcn^\gamma}
\log\frac2\eta.$ When Eq.~\eqref{eq:muhatminusmuleqSover4} holds, the triangle inequality gives
\begin{equation}
\|\widehat{\vec\mu}\|_2
\begin{cases}
\leq S/2,&M_\star\leq b,\\
\geq3S/4,&M_\star\geq cn^\gamma.
\end{cases}
\end{equation}
Thus the threshold $\|\widehat{\vec\mu}\|_2=5S/8$ distinguishes the two hypotheses with probability at least $1-\eta$.

For discovery, assume $M_\star\geq cn^\gamma$ and return $\hat{\vec u}
=\frac{\widehat{\vec\mu}}
{\|\widehat{\vec\mu}\|_2}.$ By Eq.~\eqref{eq:first-vector-tail-simple}, choosing
\begin{equation}
t\geq\frac{10m}{3pc\delta n^\gamma}
\log\frac2\eta
\end{equation}
ensures, with probability at least $1-\eta$, that
\begin{equation}
\label{eq:first-relative-vector-error}
\|\widehat{\vec\mu}-\vec\mu\|_2
\leq\sqrt\delta\,S
\leq\sqrt\delta\,\|\vec\mu\|_2.
\end{equation}
If $\theta$ is the angle between $\widehat{\vec\mu}$ and $\vec\mu$, then $\|\widehat{\vec\mu}-\vec\mu\|_2^2
\geq\|\vec\mu\|_2^2\sin^2\theta.$ 
Consequently, $\sin^2\theta\leq\delta$, and hence $\langle O_{\hat{\vec u}}\rangle^2
=\|\vec\mu\|_2^2\cos^2\theta
\geq(1-\delta)M_\star.
$ Finally, $m=\mathcal O(n)$ and $p=3^{-k}=\Theta(1)$ give the stated sample complexities.
\end{proof}

\subsubsection{Lower bound}

\noindent We now show that the detection bound is optimal in the worst case. As in Sec.~\ref{sec:detectionlowerbound}, we construct two states with different dominant means that are difficult to distinguish.

\begin{theorem}[Lower bound for dominant mean detection]
Fix $0<c\leq1$, $0<\gamma\leq1$, and $0<\eta\leq1/8$. For the probe set $\mathcal P=\{Z_1,\ldots,Z_n\}$, any protocol that solves detection with probability at least $1-\eta$ on every promised input requires
\begin{equation}
t=\Omega\left(n^{1-\gamma}\log\frac1\eta\right)
\end{equation}
copies in the worst case, even allowing arbitrary collective measurements.
\end{theorem}

\begin{proof}
Set $\alpha^2=cn^{\gamma-1}$ and consider the states
\begin{equation}
\ket{\psi_0}
=\frac{\ket{0^n}+\ket{1^n}}{\sqrt2},
\qquad
\ket{\psi_1}
=\sqrt{\frac{1+\alpha}{2}}\ket{0^n}
+\sqrt{\frac{1-\alpha}{2}}\ket{1^n}.
\end{equation}
For $\ket{\psi_0}$, all $\langle Z_i\rangle$ vanish, giving $M_\star=0$. For $\ket{\psi_1}$, each $\langle Z_i\rangle=\alpha$, so $M_\star=\alpha^2n=cn^\gamma$. Thus the states satisfy the two hypotheses of Eq.~\eqref{eq:detection_M}.

Their fidelity is $F=|\langle\psi_0|\psi_1\rangle|^2
=\frac{1+\sqrt{1-\alpha^2}}{2}.
$ Writing $\rho_j=\ket{\psi_j}\!\bra{\psi_j}$, the trace distance between $t$ copies is $D_t=\frac12\|\rho_0^{\otimes t}-\rho_1^{\otimes t}\|_1
=\sqrt{1-F^t}.$ By the Holevo--Helstrom theorem~\cite{helstrom1969quantum}, discrimination with error probability at most $\eta$ requires $D_t\geq1-2\eta$, or $F^t\leq4\eta(1-\eta)\leq4\eta.$ Since $F\geq1-\alpha^2/2$ and $-\log F\leq\alpha^2$, taking logarithms gives $t\geq\frac{1}{\alpha^2}\log\frac1{4\eta}
=\frac1c n^{1-\gamma}\log\frac1{4\eta}.
$ For $\eta\leq1/8$, this establishes the claimed lower bound. Since the trace-distance bound applies to arbitrary measurements on $\rho_j^{\otimes t}$, the result holds even for collective measurements across copies.
\end{proof}

\subsection{Hardness of learning higher dominant fluctuations}

\noindent We now return to the learning tasks associated with higher connected correlations. For $j=1,2$, discovery reduces to computing a vector norm or the leading eigenvector of a matrix, respectively. At third order, the relevant quantity is the connected three-point function $C_{abc}=\langle O_{\{a}O_bO_{c\}}\rangle_{\mathrm c}$, and we seek to maximize
\begin{equation}
\label{eq:third-order-objective}
F(\vec u)\coloneqq \sum_{abc}C_{abc}\hat u_a\hat u_b\hat u_c,
\qquad
\lambda_\star=\max_{\|\hat{\vec u}\|=1}F(\vec u).
\end{equation}
Alternatively, $F(\hat{\vec u})=\langle (O_{\hat{\vec u}}-\langle O_{\hat{\vec u}}\rangle)^3\rangle$, the connected third moment of $O_{\hat{\vec u}}$, and $\lambda_\star$ the \textit{tensor spectral norm} of $C$. 
\par 
It is illuminating to note that maximization of $F(\hat{\vec u})$ is mathematically equivalent to energy minimization of a spherical $p=3$-spin Hamiltonian, with $C_{abc}$ playing the role of random interactions. 
While the spherical $p=2$-spin model reduces to a matrix eigenvalue problem~\cite{kosterlitz1976spherical}, $p\geq3$ can exhibit complex energy landscapes with exponentially many metastable states, underlying the slow relaxation and dynamical arrest characteristic of mean-field glasses~\cite{kirkpatrick1987dynamics,crisanti1992spherical,castellani2005pedestrians}. This suggests the passage from $j=2$ to $j\geq 3$ may introduce genuinely new computational difficulty, which we now establish precisely for $j=3$ under a standard computational complexity hypothesis. \par

\begin{theorem}[Hardness of third-order discovery]
\label{thm:higherorderhardness}
Assume the Satisfiability Hypothesis (SH)~\cite{stearns1990power}. Then there exists a constant $\delta_0>0$ such that, for any fixed $0<\delta<\delta_0$, there is no polynomial-time classical algorithm that, given the connected three-point tensor $C_{abc}$ of an $n$-qubit state, always returns a unit vector $\hat{\vec u}$ satisfying
\begin{equation}
F(\hat{\vec u})\geq(1-\delta)\lambda_\star.
\end{equation}
\end{theorem}
We briefly review the complexity assumption entering this result. The Boolean satisfiability problem (SAT) asks whether a collection of logical clauses can be simultaneously satisfied by assigning true or false values to their variables. In 3-SAT, each clause involves at most three variables. The Exponential Time Hypothesis (ETH) asserted that solving general instances requires exponential time. SH is weaker, asserting no algorithms exist with runtime $2^{N^{1-\epsilon}}$ for any fixed $\epsilon>0$. $N$ is the input size. SH allows, for instance, an algorithm with runtime $2^{N/\sqrt{\log N}}$, while ETH does not. Recent work by OpenAI has likely disproved ETH~\cite{openai2026eth}, but SH remains compatible and highly plausible. SH has been shown to be equivalent to the widely accepted Weak ETH~\cite{mithardness2026sh}. While we adopt SH, our proof requires only that 3-SAT with $s$ clauses cannot be solved in time $\exp[\O(\sqrt{s}\,\mathrm{polylog}\,s)]$.\par 
\begin{proof}[Proof of Thm.~\ref{thm:higherorderhardness}]
We begin with a result on optimizing three-index tensors. For a real tensor $T_{abc}$, define
\begin{equation}
\Lambda(T)=
\max_{\|\vec x\|=\|\vec y\|=\|\vec z\|=1}
\left|\sum_{abc}T_{abc}x_ay_bz_c\right|.
\end{equation}
Ref.~\cite{harrow2013testing} establishes this hardness for some fixed constants $0<\alpha<\beta<1$: distinguishing $\Lambda(T)\leq\alpha$ from $\Lambda(T)\geq\beta$ in polynomial time would imply 3-SAT with $s$ clauses can be solved in $\exp[\O(\sqrt{s}\,\mathrm{polylog}\,s)]$ time. We choose $\delta_0<1-\alpha/\beta$, so that $\alpha<(1-\delta)\beta$ for every $0<\delta<\delta_0$. \par 
We now embed the hardness of the preceding problem into the optimization of $F(\hat{\vec u})$. Consider $3d$ qubits divided into three equal groups, and let $Z_a^{(r)}$ denote the Pauli $Z$ on site $a$ of group $r$. Given $T$, consider
\begin{equation}
\label{eq:cubic-hard-state}
\rho_T=\frac{1}{2^{3d}}\left(
I+\varepsilon\sum_{abc}T_{abc}
Z_a^{(1)}Z_b^{(2)}Z_c^{(3)}
\right),
\end{equation}
with $\varepsilon=
\frac{1}{2\max\{1,\sum_{abc}|T_{abc}|\}}$, chosen to ensure that $\rho_T$ is a valid density matrix. Note that all single-site and two-site expectation values of $\rho_T$ vanish because they contain only Pauli strings of weight three. Moreover,
\begin{equation}
\label{eq:cubic-correlators}
\langle Z_a^{(1)}Z_b^{(2)}Z_c^{(3)}\rangle_{\mathrm c}
=\varepsilon T_{abc}.
\end{equation}
These, together with permutations of their indices, are the only nonvanishing third-order connected correlation functions. In particular, correlations involving repeated site indices vanish because $Z_i^2=I$ and $\langle Z_i\rangle=0$. \par 

Next, consider the observable
$O_{\vec u}=\sum_a x_aZ_a^{(1)}+\sum_b y_bZ_b^{(2)}+\sum_c z_cZ_c^{(3)}$,
where $\vec u=(\vec x,\vec y,\vec z)$ is normalized. Using Eq.~\eqref{eq:cubic-correlators}, we have
\begin{equation}
\label{eq:cubic-hard-objective}
F(\vec u)=6\varepsilon\sum_{abc}T_{abc}x_ay_bz_c.
\end{equation}
 It is straightforward to see that $F(\vec u)\leq 6\varepsilon\Lambda(T)\|\vec x\|\|\vec y\|\|\vec z\|$, and, subject to $\|\vec x\|^2+\|\vec y\|^2+\|\vec z\|^2=1$, the right-hand side is maximized when $\|\vec x\|=\|\vec y\|=\|\vec z\|=1/\sqrt3$. Next, let $\vec x_\star,\vec y_\star,\vec z_\star$ be unit vectors attaining $\Lambda(T)$, i.e. $\sum_{abc}T_{abc}[x_\star]_a[y_\star]_b[z_\star]_c=\Lambda(T)$. It follows that the optimum has $\vec u_\star=(\vec x_\star,\vec y_\star,\vec z_\star)/\sqrt3$, giving
\begin{equation}
\label{eq:cubic-hard-lambda}
\lambda_\star=F(\vec u_\star)=
\frac{2\varepsilon}{\sqrt3}\Lambda(T).
\end{equation}

Finally, suppose a polynomial-time algorithm returns $\hat{\vec u}$ satisfying $F(\hat{\vec u})\geq(1-\delta)\lambda_\star$. Then
\begin{equation}
\begin{aligned}
\Lambda(T)\geq\beta
&\ \Longrightarrow\
F(\hat{\vec u})\geq
\frac{2\varepsilon}{\sqrt3}(1-\delta)\beta,\\
\Lambda(T)\leq\alpha
&\ \Longrightarrow\
F(\hat{\vec u})\leq
\frac{2\varepsilon}{\sqrt3}\alpha.
\end{aligned}
\end{equation}
These cases are distinguishable, since $\alpha<(1-\delta)\beta$. Hence such an algorithm would also solve the tensor optimization problem in polynomial time, contradicting SH through Ref.~\cite{harrow2013testing}.
\end{proof} 
\noindent We may note that $\rho_T$ was diagonal, mixed, and the probe operators were commuting. Hence the obstruction detailed above is not fundamentally quantum, and requires neither entanglement nor noncommuting measurements. We conjecture the hardness persists for $j\geq 4$ and with a restriction to pure states.

\section{Applications}
\subsection{Transverse-field Ising model}
\label{sec:tfim}

\begin{figure}
    \centering
\includegraphics[width=\linewidth]{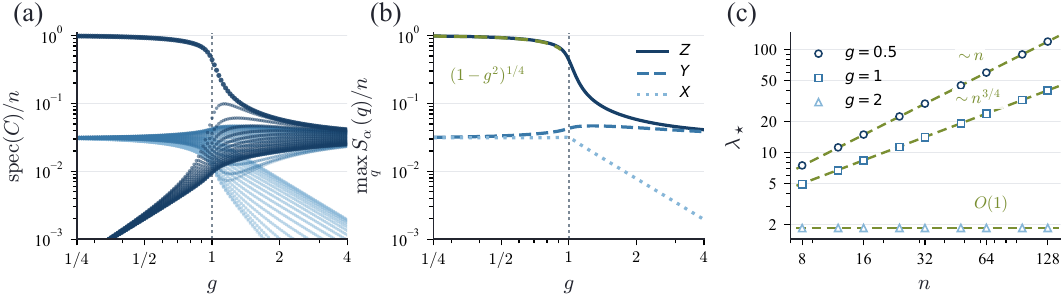}
    \caption{\textbf{Transverse-field Ising model (TFIM).} (a) Correlation spectrum $\mathrm{spec}(C)$ for single-site operators $\mathcal{P}_1$ [Eq.~\eqref{eq:P1single}] in the TFIM ground state, for $n=32$ with periodic boundary conditions, as a function of transverse field $g$. Different colors correspond to the $X,Y,Z$ sectors of $C$ [Eq.~\eqref{eq:Ctodeltac}]. (b) Maximum correlation matrix eigenvalue within each sector $\alpha = X,Y,Z$. For fixed $0\leq g<1$, $\max_q S_Z(q)\sim n(1-g^2)^{1/4}$ as $n\to\infty$. (c) Scaling of $\lambda_\star$, the maximal eigenvalue [which we prove is equal to $S_Z(q=0)$] in the ferromagnetic, critical, and paramagnetic regimes, illustrating Eq.~\eqref{eq:lambdastarTFIM}.}
\label{fig:TFIMcorrelationspectrum}
\end{figure}

\noindent In this section, we study the exact ground state of the transverse-field Ising model (TFIM) from the perspective of dominant fluctuations. With $n$ even and periodic boundary conditions, 
\begin{equation}
    H_{\mathrm{TFIM}} = -\sum_{i=0}^{n-1} Z_i Z_{i+1} -g\sum_{i=0}^{n-1}X_i,
\end{equation}
which is a ferromagnet (paramagnet) for $|g|<1$ ($|g|>1$). We adopt the single-site operator set
\begin{equation}\label{eq:P1single}
    \mathcal{P}_1 = \{X_j,Y_j,Z_j\}_{j=1,\ldots,n},
\end{equation}
for which substantial analytical progress is possible. We first state our main results. At large $n$, the dominant variance takes the form
\begin{equation}\label{eq:lambdastarTFIM}
\lambda_\star =
\begin{cases}
n(1-g^2)^{1/4}+\O(1), & 0\leq g<1,\\
K_0 n^{3/4}+\O(1), & g=1,\\
\O(1), & g>1,
\end{cases}
\end{equation}
where $K_0 \approx 1.05393...$, as illustrated in Fig.~\ref{fig:TFIMcorrelationspectrum}. (Note $n^{3/4} = n^{1-2\Delta_\sigma}$ where $\Delta_\sigma = 1/8$ is the scaling dimension of the spin operator in the critical Ising model.) Our convention is to take the true finite-size ground state in the ferromagnetic regime. In all cases, the dominant fluctuation (i.e. the top eigenvector of the correlation matrix) is the $Z$ magnetization. We now derive Eq.~\eqref{eq:lambdastarTFIM}. \par 

We denote the Paulis in $\mathcal{P}_1$ by $\sigma_j^\alpha$ and the real symmetrized correlation matrix by
\begin{equation}
    C_{\alpha j,\beta \ell} = \frac12 \left\langle \{\sigma_j^\alpha - \langle \sigma_j^\alpha \rangle,\sigma_\ell^\beta - \langle \sigma_\ell^\beta \rangle \}\right \rangle
\end{equation}
where the expectation is in the finite-size ground state. Translation invariance implies $C_{\alpha j,\beta \ell} = c_{\alpha\beta}(\ell-j)$ where $\ell-j$ is understood mod $n$. The global $\prod_j X_j$ symmetry enforces the vanishing of the $XY$ and $XZ$ blocks of $c_{\alpha\beta}$. Moreover, the Hamiltonian is real in the $Z$-basis, so the $YZ$ block vanishes as well. Therefore, we have 
\begin{equation}\label{eq:Ctodeltac}
    c_{\alpha\beta}(r) = \delta_{\alpha\beta} c_\alpha(r).
\end{equation}
Defining $S_\alpha(q) = \sum_{r=0}^{n-1} c_\alpha(r) e^{iqr}$ for momenta $q_m = 2\pi m/n$, where $m=0,\ldots, n-1$, it follows that the spectrum and dominant eigenvalue of $C_{\alpha j,\beta \ell}$ are precisely
\begin{equation}\label{eq:specCTFIM}
    \mathrm{spec}(C) = \bigcup_{\alpha,m} S_\alpha(q_m),\qquad \lambda_\star = \max_{\alpha,m} S_{\alpha}(q_m),
\end{equation}
respectively. Next, we will show that $\lambda_\star = S_Z(0)$ for all $g$ and $n$. We first consider $S_Z(q_m)$ and $S_Y(q_m)$. Working in the $X$ eigenbasis ($X_j \ket{\vec x} = x_j\ket{\vec x}$) we note $H_{\mathrm{TFIM}}\ket{\vec x} = -g\sum_j x_j \ket{\vec x} -\sum_j \ket{\vec x^{j,j+1}}$ where $\vec x^{j,j+1}$ denotes the configuration obtained from $\vec x$ by flipping $j,j+1$. By Perron-Frobenius, the ground state can be written as 
\begin{equation}
    \ket\psi = \sum_{\vec x \mid \prod_j x_j = 1} \psi_{\vec x}\ket{\vec x},\qquad \psi_{\vec x} \geq 0. 
\end{equation}
Next, consider $c_Z(r) = \langle Z_0Z_r\rangle$. Since $Z_j$ flips $x_j$, we have $c_Z(r) = \langle Z_0Z_r\rangle = \sum_{\vec x} \psi_{\vec x}\psi_{\vec x^{0r}}\geq 0$ (where we used $\langle Z_j\rangle = 0$). Moreover, because $Y_j = -iZ_jX_j$, we have $Y_0Y_r\ket{\vec x} = -x_0x_r\ket{\vec x^{0r}}$ and hence $c_Y(r) =- \sum_{\vec x} x_0x_r \psi_{\vec x}\psi_{\vec x^{0r}}$. At $r=0$, it is simple to see $c_Y(0)=c_Z(0)=1$. For $r\neq 0$, we have by triangle inequality that 
\begin{equation}
    |c_Y(r)| \leq \sum_{\vec x} \left|\psi_{\vec x}\psi_{\vec x^{0r}}\right| = \sum_{\vec x} \psi_{\vec x}\psi_{\vec x^{0r}} = c_Z(r). 
\end{equation}
It follows immediately that $ S_Z(q) \leq |S_Z(q)| \leq \sum_{r=0}^{n-1} c_Z(r) = S_Z(0) $ and similarly $ S_Y(q) \leq |S_Y(q)|\leq \sum_{r=0}^{n-1} |c_Y(r)| \leq \sum_{r=0}^{n-1} c_Z(r) = S_Z(0).$\par 

It remains to prove $S_X(q)\leq S_Z(0)$, after which the proof of $\lambda_\star = S_Z(0)$ is complete. This is considerably more involved. First, note that the second quantum Griffiths inequality implies that $c_X(r)\geq 0$ [c.f. e.g. Corollary 4.6 of Ref.~\cite{miyao2016quantum}, noting that $c_X(r) = \langle X_0X_r\rangle - \langle X_0\rangle\!\langle X_r\rangle = 4(\langle \tau_0\tau_r\rangle - \langle \tau_0\rangle\!\langle \tau_r\rangle) \geq 0$ where $\tau_j=(1+X_j)/2$]. Therefore 
\begin{equation}
    S_X(q) \leq |S_X(q)| \leq \sum_rc_X(r) = S_X(0). 
\end{equation}
It remains then to compare the uniform structure factors $S_X(0)$ and $S_Z(0)$. Introducing the momentum set $\mathcal{K} = \left\{ (2\ell+1)\pi/n \mid \ell = 0,\ldots, n-1\right\}$, an application of the standard Jordan-Wigner solution of the TFIM yields 
\begin{equation}
\begin{aligned}
    S_X(0) &= \frac{2}{n}\sum_{k\in \mathcal{K}} \frac{\sin^2 k}{1+g^2-2g\cos k}\\
    &= \frac{2}{n} \frac12 \sum_{k\in \mathcal{K}}\left( \frac{\sin^2 k}{1+g^2-2g\cos k} + \frac{\sin^2 k}{1+g^2+2g\cos k}\right)\\
    &= \frac{1}{n} \sum_{k \in \mathcal{K} }\frac{2(1+g^2)\sin^2 k}{(1+g^2)^2 - 4g^2\cos^2k}\\
    &\leq \frac{2}{1+g^2}
\end{aligned}
\end{equation}
where in the second line we've paired $k,k+\pi \in \mathcal{K}$ and the last line is equivalent to $(1+g^2)^2\sin^2k \leq (1+g^2)^2-4g^2\cos^2k$, which in turn is equivalent to $\cos^2k((1+g^2)^2-4g^2) = \cos^2k(g^2-1)^2 \geq 0$. Now, for $g\geq 1$, positivity of $c_Z(r)$ gives $S_Z(0) \geq c_Z(0) = 1$ whereas $S_X(q) \leq \frac{2}{1+g^2} \leq 1$ and hence $S_X(q) \leq S_Z(0)$ in the paramagnetic regime. Next, suppose $0\leq g\leq 1$ and $n\geq 4$. Because all the $c_Z(r) \geq 0$ and $r=1,n-1$ are distinct, we have $S_Z(0) \geq 1+2c_Z(1)$. We have
\begin{equation}
    c_Z(1) = \frac1n \sum_{k\in \mathcal{K}} \frac{1-g\cos k}{\sqrt{1+g^2-2g\cos k}} \coloneqq \frac1n \sum_{k\in \mathcal{K}} f_g(k)
\end{equation}
where the last step defines $f_g(k)$. A direct calculation gives $\pdv{f_g(k)}{g} = -\frac{g\sin^2 k}{(1+g^2-2g\cos k)^{3/2}} \leq 0$. Hence for $0\leq g \leq 1$, we have $c_Z(1;g) \geq c_Z(1;1)$, where we've displayed the $g$ dependence explicitly. At criticality, $f_1(k) = \left| \sin \frac{k}{2}\right|$, and 
\begin{equation}
    c_Z(1;1) = \frac1n \sum_{\ell=0}^{n-1}\sin\left(\frac{(2\ell+1)\pi}{2n}\right) = \frac{1}{n\sin(\pi/2n)} \geq \frac{2}{\pi} > \frac12. 
\end{equation}
It follows that $S_Z(0) \geq 1+2c_Z(1) >2$ while on the other hand $S_X(q) \leq \frac{2}{1+g^2} \leq 2$ and hence $ S_X(q) \leq S_Z(0).$ Combined with Eq.~\eqref{eq:specCTFIM}, we have
\begin{equation}
    \lambda_\star = S_Z(0). 
\end{equation}
\par 
Having established $\lambda_\star = S_Z(0) $, we now study its leading large-$n$ behavior as $g$ is varied. We have $S_Z(0) = \sum_j \langle Z_0Z_j\rangle$, and in the ferromagnetic regime $\lim_{j\to \infty} \langle Z_0Z_j\rangle = m_Z^2 = (1-g^2)^{1/4}$~\cite{pfeuty1970one}. Hence $S_Z(0) \approx n(1-g^2)^{1/4}$. To see that the correction is actually $\O(1)$, note that $|\langle Z_0Z_r\rangle - m_Z^2| \lesssim e^{-r/\xi(g)}$ where $\xi(g)\sim$ correlation length, and the sum of these exponentially decaying corrections is $\O(1)$ as long as the correlation length is finite. Next, at criticality, we have $\langle Z_0 Z_r \rangle\sim Ar^{-1/4}$ because the Ising order parameter has scaling dimension $\Delta_\sigma = 1/8$. Therefore, at large $n$, 
\begin{equation}
    S_Z(0) \sim \sum_{r=1}^n r^{-1/4} \sim \int_1^n \mathrm{d}r\,r^{-1/4} \sim n^{3/4}.
\end{equation}
To pin down the coefficient we note that, on a finite-size chain with periodic boundary conditions at large $n$, $S_Z(0) = A_\sigma \sum_{r=1}^{n-1}[(n/\pi)\sin(\pi r/n)]^{-1/4} + \O(1)$ with $A_\sigma \approx 0.645...$ a lattice-to-continuum matching constant~\cite{pfeuty1970one}. Evaluating this by integral approximation gives $S_Z(0)= K_0n^{3/4}+\O(1)$ where 
\begin{equation}
    K_0 = A_\sigma \pi^{1/4} \int_0^1 \mathrm{d}u\, [\sin(\pi u)]^{-1/4} = A_\sigma \pi^{-1/4} \frac{\Gamma(3/8)}{\Gamma(7/8)}\approx 1.05393.
\end{equation}
Finally, for $g>1$, we have $S_Z(0)\sim \O(1)$ because $\langle Z_0Z_j\rangle$ decays exponentially in $j$. This establishes Eq.~\eqref{eq:lambdastarTFIM}.\par 

So far, we have assumed the operator set consists only of single-site operators. We could consider larger operator sets such as $\mathcal{P}_2 = \{\sigma_j^\alpha,\sigma_j^\beta \sigma_{j+1}^\alpha \mid \alpha,\beta =x,y,z\}_{j=1,\ldots, n},$ 
the set of spatially 2-local Pauli operators. It is likely that analytical results are possible here as well. We have numerically explored this case as well for finite $n$ and found that the qualitative scaling with $n$ remains the same. \par 

\subsection{Other numerics}
\label{sec:numerical_learning}

\begin{figure}
    \centering
    \includegraphics[width=\linewidth]{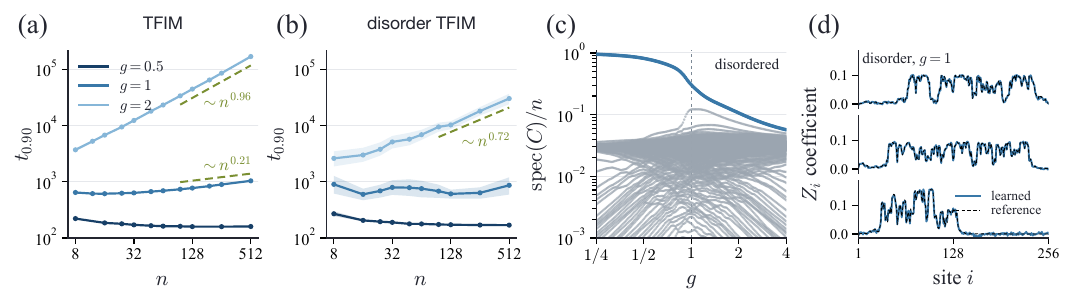}
   \caption{\textbf{Transverse-field Ising model.} (a),(b) Copies $t_{0.90}$ required for $90\%$ mean variance recovery in clean and disordered chains, respectively, for $g=0.5,1,2$. Dashed lines indicate finite-size power-law fits. (c) Mean covariance eigenvalues for four disorder realizations at $n=32$, normalized by $n$, versus $g$; the largest eigenvalue is highlighted. (d) Learned and reference $Z_i$ coefficients for three disordered chains at $g=1$. Shaded bands in (a),(b) are pointwise $95\%$ confidence intervals.}    \label{fig:num_tfim}
\end{figure}

\noindent We now numerically investigate the discovery protocol developed in Sec.~\ref{sec:discovery}, using ground states of the transverse-field Ising model, its disordered counterpart, the frustrated ANNNI chain, and 1D and 2D Heisenberg models. As we will see, learning can be more efficient than suggested by our sample complexity upper bounds. Notably, we find that disorder can reduce the sample complexity.

For the Ising models, we obtain matrix-product-state (MPS) approximations to the ground states. For the Heisenberg models, we use exact diagonalization. We implement the discovery protocol as follows:
\begin{enumerate}
\item On each copy of the state $\rho=|\psi\rangle\langle\psi|$, independently choose a random Pauli observable $B_i\in\{X_i,Y_i,Z_i\}$ at every site and measure its eigenvalue $s_i=\pm1$. The joint outcomes follow the Born probabilities
\begin{equation}
\Pr(\vec s\mid\vec B)=
\Tr\left[\rho\prod_{i=1}^n\frac{I+s_iB_i}{2}\right].
\end{equation}
We record the outcomes as a vector $\vec x\in\mathbb R^{3n}$, with entries $x_{i\alpha}=s_i\mathbbm{1}[B_i=\sigma_i^\alpha]$, where $\alpha=X,Y,Z$.

\item Pair independently measured copies, with independent basis choices, and construct
\begin{equation}
\vec z_r=\frac{3}{\sqrt2}(\vec x_{2r-1}-\vec x_{2r}),
\qquad
\widehat C_t=\frac{2}{t}\sum_{r=1}^{t/2}\vec z_r\vec z_r^\top-2I,
\end{equation}
where $t$ counts physical copies. This is the unbiased single-site estimator used in the main text.

\item Compute a normalized leading eigenvector $\hat{\vec u}_t$ of $\widehat C_t$, defining the learned observable $O_{\hat{\vec u}_t}=\sum_{i,\alpha}[\hat{\vec u}_t]_{i\alpha}\sigma_i^\alpha$. We evaluate its recovered variance,
\begin{equation}
\label{eq:num_recovery}
R(t)=\frac{\mathrm{Var}(O_{\hat{\vec u}_t})}
{\mathrm{Var}(O_\star)}
=\frac{\hat{\vec u}_t^\top C\hat{\vec u}_t}{\lambda_\star}.
\end{equation}
The true correlation matrix $C$ is computed independently from the ground state and used only to evaluate the learned observable, not as input to the learning algorithm.
\end{enumerate}
We define the \textit{discovery loss} and the $90\%$ recovery threshold by
\begin{equation}
\label{eq:num_loss}
\mathcal L(t)=1-\mathbb E[R(t)],
\qquad
\mathcal L(t_{0.90})=0.1,
\end{equation}
respectively. Here, the expectation is over randomized measurement datasets, including basis choices and measurement outcomes. For the neural-network comparison below, we also average over random network initializations. For disordered systems, we also average over disorder realizations, normalizing $R(t)$ by the optimal variance of each realization before averaging.

\textit{Transverse-field Ising model.}
We begin with the open-chain Hamiltonian $H=-\sum_{i=1}^{n-1}Z_iZ_{i+1}-g\sum_{i=1}^nX_i$. As established analytically in Sec.~\ref{sec:tfim}, the dominant variance scales as $\lambda_\star\sim n$, $n^{3/4}$, and $\O(1)$ in the ordered, critical, and paramagnetic regimes, respectively. The critical exponent $3/4=1-2\Delta_\sigma$ follows from the scaling dimension $\Delta_\sigma=1/8$ of the Ising order parameter. By Theorem~\ref{thm:discovery}, these scalings yield an upper bound of $\O(n^{1-\gamma}\log n)$ copies at fixed accuracy and confidence, where $\lambda_\star\sim n^\gamma$. Consistent with this hierarchy, the numerical learning cost is nearly independent of system size in the ordered phase, grows slowly at criticality, and approximately linearly in the paramagnet [Fig.~\ref{fig:num_tfim}(a)].

Interestingly, the numerical learning cost grows more slowly than this upper bound suggests. For example, at criticality we find $t_{0.90}\sim n^{0.21}$ (fit to a power law up to $n=512$), compared with the theoretical upper bound $\O(n^{1/4}\log n)$ [Fig.~\ref{fig:num_tfim}(a)]. Although finite-size corrections may still be significant, this suggests that the discovery protocol can perform more efficiently on physical critical states than its general worst-case bound predicts. Indeed, $t_{0.90}$ remains of order $10^3$ physical copies even at the largest sizes studied.

\textit{Random-bond Ising model.}
We next consider the disordered Hamiltonian $H=-\sum_{i=1}^{n-1}e^{u_i}Z_iZ_{i+1}-g\sum_{i=1}^{n}e^{v_i}X_i$, where $u_i,v_i$ are independently uniform on $[-1,1]$. 
We find that disorder can substantially reduce the measurement cost, particularly in the paramagnetic regime [Figs.~\ref{fig:num_tfim}(a),(b)]. At $g=2$, finite-size fits give $t_{0.90}\sim n^{0.72}$ with disorder, compared with $n^{0.96}$ in the clean case. At the same time, disorder changes the spatial structure of the dominant observable.

In the clean TFIM, the dominant fluctuation is approximately uniform. Disorder can instead produce strongly inhomogeneous modes, which our protocol reconstructs directly from randomized measurements [Fig.~\ref{fig:num_tfim}(d)]. The larger dominant variance of the disordered chains may partly explain their reduced learning cost, although the rest of the correlation spectrum and measurement noise may also contribute. Thus, disorder can make the dominant fluctuation spatially more complicated, while nevertheless making it easier to learn.

\begin{figure}
    \centering
    \includegraphics[width=\linewidth]{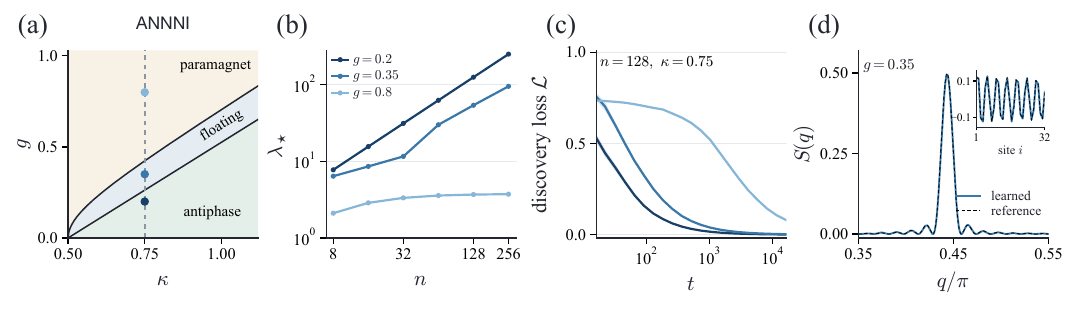}    \caption{\textbf{ANNNI model.} (a) Schematic phase diagram, showing the three fields studied at next-nearest-neighbor coupling $\kappa=0.75$~\cite{beccaria2007evidence}. (b) Dominant variance $\lambda_\star$ versus $n$. (c) Discovery loss versus physical copies at $n=128$. (d) Fourier power of the learned and reference fluctuations at $g=0.35$; inset: their real-space $Z_i$ coefficients.}
    \label{fig:num_annni}
\end{figure}
\textit{ANNNI model.}
Finally, we consider the transverse-field axial next-nearest-neighbor Ising (ANNNI) chain,
\begin{equation}
H=-\sum_iZ_iZ_{i+1}
+0.75\sum_iZ_iZ_{i+2}
-g\sum_iX_i,
\end{equation}
with open boundaries. The phase diagram of this frustrated model contains a commensurate antiphase, an intermediate incommensurate floating regime, and a paramagnet~\cite{beccaria2007evidence}, as illustrated in Fig.~\ref{fig:num_annni}(a). In Fig.~\ref{fig:num_annni}(c), we find that the measurement cost increases from the antiphase to the floating regime and paramagnet.

In the floating regime, the dominant fluctuation has an incommensurate wavevector $q_\star\simeq0.443\pi$, corresponding to a wavelength of approximately $4.5$ sites. Our protocol reconstructs both its spatial modulation and its Fourier peak [Fig.~\ref{fig:num_annni}(d) and inset]. Although this wavevector is close to the commensurate period-four value $\pi/2$, the accumulated phase mismatch means that even an optimized period-four standing wave captures only about $3\%$ of the optimal variance. By contrast, our learned observable achieves $R\simeq0.99$ using $4096$ copies, without any assumed wavevector or spatial ansatz.

\textit{Neural-network comparison.}
We compare our discovery protocol with a recurrent neural network (RNN). The comparison in the main text includes a critical transverse-field Ising chain, a clean frustrated Heisenberg chain, and a two-dimensional disordered Heisenberg model. For the Heisenberg models, we obtain reference ground states by exact diagonalization.

The RNN learns the distribution of measurement outcomes as follows. It processes a record one site at a time, using a hidden state to summarize the preceding basis choices and outcomes. At each site, it predicts an outcome probability for each Pauli basis. Thus, the model takes the form
\begin{equation}
q_\theta(\vec s\mid\vec B)
=
\prod_{i=1}^{n}
q_\theta(s_i\mid B_i,\vec B_{<i},\vec s_{<i}),
\end{equation}
where $\theta$ denotes the network parameters and the subscript $<i$ denotes preceding sites. We implement the hidden-state update using a gated recurrent unit. Training maximizes the likelihood of the observed records. We reserve $20\%$ of the measurement records for validation and select the network parameters with the best held-out likelihood. 

After training, we generate synthetic measurement records from the network. These records, together with the network's conditional probabilities, give an estimate of the correlation matrix, whose leading eigenvector defines the RNN's estimate for the dominant fluctuation. We evaluate performance using Eq.~\eqref{eq:num_recovery}. For the disordered model, we use four disorder realizations. The ribbons show $95\%$ confidence intervals.\par 

Taken together, these results demonstrate the unsupervised discovery of spatially localized and incommensurate collective fluctuations, with learning costs that can improve upon the scaling suggested by our general upper bounds.

\bibliography{bib}